\documentclass[11pt,a4paper]{article}

\usepackage[utf8]{inputenc}
\usepackage[T1]{fontenc}
\usepackage{lmodern}
\usepackage[a4paper,margin=2.5cm]{geometry}
\usepackage{amsmath,amssymb,amsthm}
\usepackage{graphicx}
\usepackage{xcolor}
\usepackage{array}
\usepackage{booktabs}
\usepackage{caption}
\usepackage{enumitem}
\usepackage{microtype}
\usepackage[numbers,sort&compress]{natbib}
\usepackage{hyperref}

\hypersetup{colorlinks=true,linkcolor=blue!45!black,citecolor=blue!45!black,urlcolor=blue!45!black,pdftitle={Hidden interference order: a graded form of contextuality for scattering experiments},pdfauthor={Tahmeed Hossain}}
\setlist{itemsep=2pt,topsep=4pt}
\allowdisplaybreaks

\theoremstyle{plain}
\newtheorem{theorem}{Theorem}
\newtheorem{lemma}{Lemma}
\newtheorem{proposition}{Proposition}
\theoremstyle{definition}
\newtheorem{definition}{Definition}
\theoremstyle{remark}

\newcommand{\FF}{\mathbb{F}_2}
\newcommand{\E}{\mathrm{E}}
\newcommand{\per}{\operatorname{per}}
\newcommand{\re}{\operatorname{Re}}
\newcommand{\abs}[1]{\lvert #1\rvert}
\newcommand{\ket}[1]{\lvert #1\rangle}
\newcommand{\Fbar}{\overline{F}}
\newcommand{\Gbar}{\overline{G}}

\title{Hidden interference order: a graded form of contextuality\\ for scattering experiments}
\author{Tahmeed Hossain\\[2pt]
\small Department of Theoretical Physics, University of Dhaka, Dhaka 1000, Bangladesh}
\date{28 December 2026}

\begin{document}
\maketitle

\begin{abstract}
\noindent
Quantum interference is pairwise. The detection probability of one particle contains interference terms between two open channels and none between three or more, and a $j$-fold coincidence rate of $N$ independent identical particles is a sum over groups of $j$ particles. We ask whether an account in which every particle takes a definite channel can have bounded order as well. In such an account a particle responds to the status of the other channels, open or closed, occupied or empty, and its order $m$ is the largest number of other channels that act jointly. Three inequalities show that no fixed order suffices. (i) One particle in $n$ channels, in runs with at most two open channels, can exclude order $m$ if $n\ge m^2+2$, and every rule by which the particle inspects at most $m$ other channels if $n\ge m+2$. (ii) For $N$ sources of single bosons at a Sylvester interferometer, runs with two and three bosons exclude order $m$ if $N\ge16m^2+3$. (iii) For single fermions and $2^\nu$ channels, runs with two fermions exclude order zero if $N\ge2\nu+3$, by a parity argument, and order $m\ge1$ if $N\ge68m^2(\nu+1)^2$. The square-root growth of the order with the number of channels is optimal for such runs, in (iii) up to a logarithmic factor. For one particle we give a necessary and sufficient criterion for order one, and the order of a balanced family of up to 466 channels; three bosons in a balanced four-port have order exactly one. Order one is transformation noncontextuality for random blocking. With signed weights, order one suffices for one particle and order zero for several. Locality excludes every order. We apply this to arrays of scattering centres and, with a related grading, to a medium whose coupling sets a phase. Order one can be tested with two and three photons at a time in 16 modes if their pairwise indistinguishability exceeds $0.872$ and the detected runs are a fair sample.
\end{abstract}

\section{Introduction}\label{sec:intro}

Contextuality separates quantum theory from models in which the response of a system does not depend on the context \cite{KochenSpecker1967,Spekkens2005}. In its usual form the contexts are sets of compatible measurements on a prepared state. Scattering experiments do not have this form. The quantities that are recorded in the final state commute, and for a fixed arrangement of the experiment their statistics therefore have a local hidden-variable model \cite{Abel1992,Abel2026}; recent proposals for collider experiments aim at the noncontextual ones among these models \cite{Fucci2026,Asljung2026}. What can be varied is the arrangement: which scattering centres or paths are present, which sources are active, or how strongly a medium acts on the particle. In this paper the arrangement is the context.

The probability that one particle is detected behind a stage with several open channels contains interference terms between pairs of channels and none that involve three or more channels jointly \cite{Sorkin1994}. Experiments with three slits and with five paths agree with this rule \cite{Sinha2010,Kauten2017}. For $N$ independent identical particles, the rate of a $j$-fold coincidence is a sum of contributions of groups of $j$ particles (Lemma~\ref{lem:observed}). In this sense the observed order of interference is low.

This paper asks for the order on the hidden side. Consider an account of such an experiment in which every particle takes a definite channel, or comes from a definite source, and in which the other channels influence only what the particle does next. The influence may depend on which other channels are open or closed, occupied or empty. If it is unrestricted, an account of this kind exists for all data. We ask how many other channels have to act jointly. The largest number that does is the \emph{order} of the account, and the smallest order that suffices is the \emph{hidden interference order} of the data.

\begin{figure}[t]
\centering
\includegraphics[width=\textwidth]{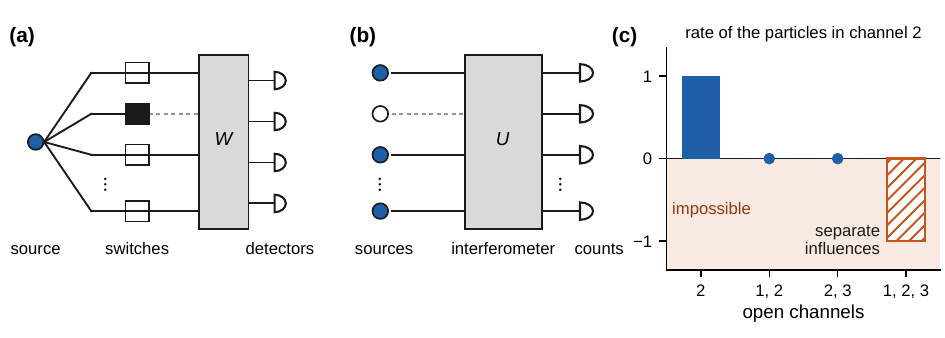}
\caption{(a) One quantum behind $n$ channels, each of which can be closed. (b) Several quanta: $N$ sources, each of which can be switched off, feed a fixed interferometer with counting detectors. (c) The smallest example. For the amplitudes $+1,-1,+1$, the particles that take channel~2 arrive at rate $1$ if channel~2 is alone and at rate $0$ if one more channel is open. Separate influences of channels~1 and~3 (order one) would give the rate $-1$ with all three open.}
\label{fig:setting}
\end{figure}

\paragraph{The smallest example.} Three channels, for example three scattering centres that can be removed one at a time, contribute to a detector with the amplitudes $+1,-1,+1$ (Fig.~\ref{fig:setting}c). In units of the rate of a single channel, the detector fires at rate $1$ if one channel is open, at rate $0$ for channels $\{1,2\}$ and for channels $\{2,3\}$, at rate $4$ for $\{1,3\}$, and at rate $1$ if all three are open. The last number equals $0+0+4-1-1-1$, as the pairwise law requires. Suppose that each detected particle came through one channel. The particles of channel~2 arrive at rate $1$ if channel~2 is alone, and at rate $0$ if exactly one of the channels~1 and~3 is open as well. If channels~1 and~3 influenced them separately, that is additively, their rate with both open would be $1-1-1=-1$. The two channels have to act jointly, although the statistics contain no term that involves three channels.

\paragraph{Results.} Table~\ref{tab:results} lists the main results.
\begin{itemize}
\item \emph{Bounded order is excluded} (Sec.~\ref{sec:unbounded}). Theorems~\ref{thm:one}, \ref{thm:bosons} and~\ref{thm:fermions} are inequalities that every account of order $m$ obeys. Quantum theory violates them for sufficiently many channels, although only runs with at most two open channels, with two and three bosons, or with two fermions are used. The number of particles in a run is thus fixed, and what grows is the number of channels that a particle has to take into account in order to find out which of them are open or occupied. For runs with a bounded number of quanta, order $O(\sqrt N)$ always suffices (Proposition~\ref{prop:sqrt}). The square-root growth in the three theorems is therefore optimal, for fermions up to a logarithmic factor.
\item \emph{Exact results at small order} (Sec.~\ref{sec:exact}). Theorem~\ref{thm:flow} gives necessary and sufficient conditions for order one with one particle, for one detector and for all detectors together. Theorems~\ref{thm:two} and~\ref{thm:balanced} treat detectors of arbitrarily small efficiency. For equal numbers of channels with amplitudes $+1$ and $-1$ the required order follows from a problem in one variable, which we solve exactly up to order 20. Four channels never need more than order two if the detector is weak (Proposition~\ref{prop:four}). For two particles, order zero has a simple criterion (Proposition~\ref{prop:pair}), and three bosons in a balanced four-port have hidden order exactly one (Proposition~\ref{prop:three}).
\item \emph{Meaning of the order} (Sec.~\ref{sec:meaning}). Order one is transformation noncontextuality in the sense of Ref.~\cite{Spekkens2005} for random blocking of channels. The data are contextual in this sense if order one fails, and the exclusion of a higher order also covers models that are contextual already. With weights that may be negative, order one suffices for one particle and order zero for several. If the switches are operated at separate places, locality excludes every order.
\item \emph{Applications to scattering} (Sec.~\ref{sec:scattering}). For three identical scattering centres on a line, with phase step $\vartheta$ between neighbours and visibility $V$, order one fails if and only if $V\cos\vartheta<-3/4$. For arrangements that shift phases and close no channel, the order is replaced by the copy number, the number of particles that would have to share the arrangement in order to reveal what the hidden description knows about it. For a medium whose effective coupling takes $2N$ equally spaced values over a period, the smallest copy number is $\lceil N/2\rceil$.
\end{itemize}

\begin{table}[t]
\centering
\caption{Main results. ``Inspections'' and ``order'' are defined in Sec.~\ref{sec:order}; a description with $m$ inspections has order at most $m$. The number $r_\nu\le 2\nu+2$ is defined in Lemma~\ref{lem:clique}. In the first line the efficiency $\eta$ of the detector for one channel has to be close to one for the statement on the order; the condition for general $\eta$ is given in Theorem~\ref{thm:one}.}
\label{tab:results}
\small
\renewcommand{\arraystretch}{1.15}
\begin{tabular}{@{}>{\raggedright\arraybackslash}p{4.3cm}>{\raggedright\arraybackslash}p{2.7cm}>{\raggedright\arraybackslash}p{2.7cm}>{\raggedright\arraybackslash}p{3.4cm}l@{}}
\toprule
Experiment & Runs used & $m$ inspections are excluded if & order $m$ is excluded if & \\
\midrule
One quantum, $n$ channels & one or two open channels & $n\ge m+2$ & $n\ge m^2+2$ & Thm.~\ref{thm:one}\\
One quantum, $2p$ channels, any detector efficiency & all & --- & $p\ge 2m^2+1$ & Thm.~\ref{thm:balanced}\\
$N$ boson sources, Sylvester interferometer & two or three bosons & $N\ge 16m+2$ & $N\ge 16m^2+3$ & Thm.~\ref{thm:bosons}\\
$N$ fermion sources, Sylvester interferometer, $2^\nu$ channels & two fermions & $N>(1+2m)\,r_\nu$ & $N\ge17\,m^2r_\nu^2$, $m\ge1$ & Thm.~\ref{thm:fermions}\\
\bottomrule
\end{tabular}
\end{table}

\paragraph{Method.} The proofs in Sec.~\ref{sec:unbounded} have a common core, Lemma~\ref{lem:endpoint}: if a polynomial $q$ of degree $m$ takes values between $0$ and $1$ on $[0,1]$, then $q'(0)\ge-m^2\sqrt{q(0)}$. The argument is close to the polynomial method for quantum query algorithms \cite{Beals2001}, in which $T$ queries give acceptance probabilities of degree at most $2T$. Here one quantum corresponds to one query of the switches. The method is applied not to the observed probabilities but to the hidden responses, which quantum theory forces to be far from low-degree functions.

\paragraph{Assumptions and limits.} Four premises enter, and Sec.~\ref{sec:premises} discusses them. Every particle has a definite channel, or a definite source and a definite exit. Its hidden state does not depend on the positions of the switches. Randomness that several particles share belongs to the hidden state. The responses are probabilities in every configuration, tested or not. Accounts of unrestricted order always exist, so hidden variables as such are not excluded; for one particle in a network of paths there is even a local model \cite{Blasiak2018}. The pilot-wave theory, in which the guidance depends on all open channels through the wave function \cite{Bohm1952a,Bohm1952b}, is an account of unrestricted order. The results quantify how much of the status of the other channels must enter the response of each particle under the four premises.

\section{Experiments and their observed order}\label{sec:experiments}

\subsection{One quantum behind \texorpdfstring{$n$}{n} channels}

A source prepares one quantum in the state $\sum_k\psi_k\ket{k}$ over $n$ mutually exclusive channels, such as paths, slits or scattering centres. Each channel has a switch. It is open, or it is closed by an absorber; a scattering centre is removed. Behind the switches follow a fixed unitary matrix $W$ and detectors. If $S\subseteq[n]=\{1,\dots,n\}$ is the set of open channels, detector $b$ fires with probability
\begin{equation}
P_S(b)=\Bigl|\sum_{k\in S}W_{bk}\psi_k\Bigr|^2 .
\label{eq:one}
\end{equation}
The quantum takes channel $k$ with probability $\pi_k=\abs{\psi_k}^2$ and passes the switches with probability $\pi(S)=\sum_{k\in S}\pi_k=\sum_bP_S(b)$. For a fixed detector we omit $b$, put $A_k=W_{bk}\psi_k$ and write
\begin{equation}
P_S=\sum_{k\in S}q_k+\sum_{\{j,k\}\subseteq S}I_{jk},\qquad q_k=P_{\{k\}}=\abs{A_k}^2,\qquad I_{jk}=2\re\bar A_jA_k .
\label{eq:pairwise}
\end{equation}
Reduced coherence between the channels multiplies the terms $I_{jk}$ by a visibility $V\le1$. Equation~\eqref{eq:one} presupposes that closing one channel leaves the amplitudes of the others unchanged. For slits this is an approximation \cite{DeRaedt2012}, which paths that loop through several slits violate slightly \cite{Sawant2014}. For scattering centres it is the approximation of single scattering. An experiment has to bound the deviation.

\subsection{Several quanta}

There are $N$ sources. Each sends one quantum into its own in-channel if it is switched on. The set $A\subseteq[N]$ of active sources is called the \emph{context}. The quanta are independent, and they are indistinguishable bosons or fermions. A fixed passive interferometer or scatterer takes them to $K$ out-channels, where they are counted. Its amplitudes $U_{ba}$ satisfy $\sum_b\bar U_{ba}U_{ba'}=\delta_{aa'}$. A count pattern is a multiset $B$ of $\abs A$ out-channels. Its probability is
\begin{equation}
P_A(B)=\frac{\abs{\per_\pm U_{B,A}}^2}{\prod_b n_b(B)!},
\label{eq:many}
\end{equation}
where $U_{B,A}$ is the matrix of the amplitudes from the in-channels in $A$ to the out-channels in $B$, $\per_+$ is the permanent (bosons), $\per_-$ is the determinant (fermions), and $n_b(B)$ is the multiplicity of $b$ in $B$.

\subsection{Observed order}

Let $E$ be a finite set. Every function $f$ of the subsets $S\subseteq E$ has a unique expansion
\begin{equation}
f(S)=\sum_{T\subseteq S}c(T),\qquad c(T)=\sum_{R\subseteq T}(-1)^{\abs T-\abs R}f(R).
\label{eq:moebius}
\end{equation}
The \emph{order} of $f$ is the largest $\abs T$ with $c(T)\ne0$, and zero if $f$ is constant. In terms of the indicators $x_i\in\{0,1\}$ of $i\in S$, it is the degree of the multilinear polynomial $\sum_Tc(T)\prod_{i\in T}x_i$. The term $c(T)$ is the joint influence of the elements of $T$, beyond the influences of its proper subsets.

\begin{lemma}[Observed order]\label{lem:observed}
Let the quanta of the active sources $A$ pass a network $W_1$, switches $x\in\{0,1\}^n$ in its $n$ inner channels, and a network $W_2$, and put $\Gamma(x)=W_2\operatorname{diag}(x)\,W_1$. For detectors $b_1,\dots,b_j$, the coincidence rate $C_j=\langle a^\dagger_{b_1}\cdots a^\dagger_{b_j}a_{b_j}\cdots a_{b_1}\rangle$ is
\begin{equation}
C_j=\sum_{J\subseteq A,\ \abs J=j}\abs{\per_\pm \Gamma(x)_{b,J}}^2 .
\end{equation}
It has order $j$ (or vanishes) as a function of the context $A$ and order at most $2j$ as a function of the set of open channels.
\end{lemma}

\begin{proof}
The operator of detector $b$ is $a_b=\sum_a\Gamma(x)_{ba}a_a$ plus operators of absorber modes in the vacuum state, which do not contribute to normally ordered expressions. Acting on the state with one quantum in each in-channel of $A$, the product $a_{b_j}\cdots a_{b_1}$ gives $\sum_{J}\pm\per_\pm(\Gamma(x)_{b,J})\ket{A\setminus J}$. States with different $J$ are orthogonal, and $C_j$ is the squared norm. Each entry of $\Gamma(x)$ is linear in $x$, so $\abs{\per_\pm \Gamma(x)_{b,J}}^2$ is a polynomial of degree at most $2j$ in $x$, and the rule $x_k^2=x_k$ does not raise its degree.
\end{proof}

For one quantum the detection probability has order two in the channels, which is Sorkin's rule. For several quanta the mean counts have order one in the sources: they add up as if the quanta did not interfere. The coincidences between two detectors have order two. The corresponding statement for interference terms between slits, of order up to $2j$ for $j$ particles, is known \cite{Pleinert2020}.

\section{Hidden descriptions and their order}\label{sec:hidden}

\subsection{Definition}

\begin{definition}[Hidden description]\label{def:hidden}
A hidden state $\lambda$ is drawn from a probability distribution $\mu$ that does not depend on the positions of the switches.
\begin{enumerate}[label=(\alph*)]
\item \emph{One quantum.} The state $\lambda$ determines the channel $k(\lambda)$ of the quantum. If this channel is closed, the quantum is absorbed. If it is open and $S\subseteq[n]\setminus\{k(\lambda)\}$ is the set of the other open channels, the quantum reaches detector $b$ with probability $\xi(b\,|\,S;\lambda)$.
\item \emph{Several quanta.} If source $a$ is active and $S\subseteq[N]\setminus\{a\}$ is the set of the other active sources, the quantum from source $a$ leaves through out-channel $b$ with probability $\xi_a(b\,|\,S;\lambda)$. For fixed $\lambda$ and fixed context the exits of different quanta are independent.
\end{enumerate}
For every $S$, tested or not, the responses $\xi(\cdot\,|\,S;\lambda)$ are probability distributions. The description reproduces the data if averaging over $\mu$ gives $P_S(b)$, or $P_A(B)$, for all tested configurations.
\end{definition}

For one quantum we assume throughout that all detectors are recorded in the runs with a single open channel. Summing $P_{\{k\}}(b)$ over $b$ then shows that the quantum takes channel $k$ with the probability $\pi_k$.

\subsection{Order and inspections}\label{sec:order}

\begin{definition}[Order, inspections]\label{def:order}
A description has order at most $m$ if, for every $\lambda$ and every outcome, the response is a function of order at most $m$ of the set $S$ of other open channels or active sources. It has at most $m$ inspections if, for every $\lambda$, each response results from a procedure that asks for the status of other channels one at a time, at most $m$ times, where each question may depend on the previous answers, and that then fixes the exit. Random choices of the procedure are counted as part of $\lambda$. The \emph{hidden interference order} of a data set is the smallest order of a description that reproduces it.
\end{definition}

Order zero means that the other channels have no influence. Order one means that they have separate influences that add up. A bound on the number of inspections excludes every mechanism by which a particle obtains information about at most $m$ other channels, in whatever sequence and by whatever means. Orders $n-1$ and $N-1$ are no restriction, and descriptions of this kind exist for all data. For one quantum let $k(\lambda)$ have the distribution $\pi_k$ and put $\xi(b\,|\,S;\lambda)=P_{S\cup\{k(\lambda)\}}(b)/\pi(S\cup\{k(\lambda)\})$. For several quanta let $\lambda$ contain, for every context, one sample of the exits of all quanta that reproduces $P_A$.

\subsection{Premises}\label{sec:premises}

The definitions contain four premises.
\begin{enumerate}[label=(P\arabic*)]
\item \emph{Definite channels.} One quantum takes one channel. Of several quanta, each belongs to one source and leaves through one out-channel, although the data are counts and carry no labels. For one quantum the premise can be replaced by a which-channel measurement (Sec.~\ref{sec:contextuality}).
\item \emph{Independence.} The hidden state, including the channel $k(\lambda)$, is independent of the positions of the switches.
\item \emph{Shared randomness belongs to $\lambda$.} Any randomness that several quanta have in common can be moved into $\lambda$, so the independence of the exits at fixed $\lambda$ does not restrict the class of descriptions. It fixes what the order refers to, namely the response of each quantum at a given value of all shared randomness. The order of the mean exit law of a single quantum would be a weaker notion. In the interferometers of Secs.~\ref{sec:bosons} and~\ref{sec:fermions} it would be zero: all $\abs{U_{ba}}^2$ are equal there, and if the quanta are distributed at random over a count pattern drawn from $P_A$, each of them has the same uniform exit law in every context. At order zero the premise can be stated without $\lambda$: if the joint exit law of every group of quanta does not depend on which others are present, the joint law with all $N$ sources active is itself a description of order zero.
\item \emph{Validity.} The responses are probabilities in every configuration of the switches, also in those that are not tested. The bounds on the order use this. A procedure with inspections has the property by construction, so the bounds on the number of inspections do not need it as a separate premise.
\end{enumerate}

The order is not the range of a force or the number of bodies that it couples. In a mechanical model with pair forces the exit depends nonlinearly on the forces, and its order is in general unrestricted; the same holds for a particle that is guided by a field to which all open channels contribute. The order counts how many statuses enter a response jointly, and the number of inspections counts how many statuses have to be looked up.

\subsection{Three lemmas}\label{sec:lemmas}

\begin{lemma}[Inspections and order]\label{lem:inspect}
(a) A description with at most $m$ inspections has order at most $m$. (b) Every description of order at most one can be turned into a description with at most one inspection that gives the same data.
\end{lemma}

\begin{proof}
(a) For fixed $\lambda$ the procedure is a decision tree. A given leaf is reached if and only if at most $m$ statuses have prescribed values. The indicator of this event is a product of at most $m$ factors $x_i$ or $1-x_i$, and the response is a sum of such products.

(b) Fix $\lambda$ and one quantum, and write its response as $\xi(b\,|\,S)=\xi_0(b)+\sum_{i\in S}d_i(b)$, with $\sum_bd_i(b)=0$. Put $d_i^\pm=\max(\pm d_i,0)$ and $p_i=\sum_bd_i^+(b)=\sum_bd_i^-(b)$. Then
\begin{equation}
\xi(b\,|\,S)=\Bigl[\xi_0(b)-\sum_id_i^-(b)\Bigr]+\sum_{i\in S}d_i^+(b)+\sum_{i\notin S}d_i^-(b).
\end{equation}
The bracket is the value of $\xi(b\,|\,\cdot)$ on the set $\{i:d_i(b)<0\}$ and is therefore nonnegative. Its sum over $b$ is $1-\sum_ip_i$. The response is thus the following mixture: with probability $p_i$ inspect channel $i$ and choose the exit with probabilities $d_i^+(b)/p_i$ if it is open or active and $d_i^-(b)/p_i$ if not; with the remaining probability choose the exit without inspection. The random choices, made independently for the different quanta, are added to $\lambda$.
\end{proof}

For orders above one the converse of (a) fails. The response ``channels 1, 2 and 3 do not all have the same status'' has order two but needs three inspections in the worst case. The relation between the two notions is that between polynomial degree and decision-tree depth of Boolean functions \cite{NisanSzegedy1994,BuhrmandeWolf2002}.

\begin{lemma}[Endpoint]\label{lem:endpoint}
Let $q$ be a real polynomial of degree at most $m$ with $0\le q(t)\le1$ for $0\le t\le1$.
\begin{enumerate}[label=(\alph*)]
\item $-q'(0)\le m^2\sqrt{q(0)}$ and $q'(0)\le m^2\sqrt{1-q(0)}$.
\item $\bigl|\sqrt{q(t)}-\sqrt{q(0)}\,\bigr|\le m\arcsin\sqrt t$ for $0\le t\le1$.
\end{enumerate}
\end{lemma}

\begin{proof}
Put $T(\theta)=q(\sin^2\tfrac\theta2)$. This is a real trigonometric polynomial of degree at most $m$ with $0\le T\le1$. By the Fej\'er--Riesz theorem \cite{Fejer1916}, $T(\theta)=\abs{h(e^{i\theta})}^2$ with a polynomial $h$ of degree at most $m$. Let $\Psi(\theta)=e^{-im\theta/2}h(e^{i\theta})$, so that $T=\abs\Psi^2$ and $\abs\Psi\le1$. The function $\theta\mapsto\Psi(2\theta)$ is a trigonometric polynomial of degree at most $m$. Applying Bernstein's inequality \cite{BorweinErdelyi1995} to it once and twice gives $\abs{\Psi'}\le m/2$ and $\abs{\Psi''}\le m^2/4$.

(a) We have
\begin{equation}
T''=2\abs{\Psi'}^2+2\re(\bar\Psi\,\Psi'')\ \ge\ -\tfrac12m^2\sqrt T .
\end{equation}
Since $\sin^2\frac\theta2=\frac{\theta^2}4+O(\theta^4)$, $T(0)=q(0)$ and $T''(0)=\frac12q'(0)$. This is the first inequality. The second is the first for $1-q$.

(b) For $\theta=2\arcsin\sqrt t$ the difference of $\abs{\Psi(\theta)}=\sqrt{q(t)}$ and $\abs{\Psi(0)}=\sqrt{q(0)}$ is at most $m\theta/2$.
\end{proof}

\begin{lemma}[Bounded influence]\label{lem:influence}
Let $E$ be a finite set.
\begin{enumerate}[label=(\alph*)]
\item Let $f$ be a function of order at most $m$ of the subsets of $E$ with values in $[0,1]$. Then, with $a^+=\max(a,0)$,
\begin{equation}
\sum_{z\in E}\bigl(f(\emptyset)-f(\{z\})\bigr)^+\le m^2\sqrt{f(\emptyset)},\qquad
\sum_{z\in E}\bigl(f(\{z\})-f(\emptyset)\bigr)^+\le m^2\sqrt{1-f(\emptyset)} .
\label{eq:influence}
\end{equation}
\item If the outcome whose probability is $f$ results from at most $m$ inspections of elements of $E$, the two bounds become $m\,f(\emptyset)$ and $m\,(1-f(\emptyset))$.
\end{enumerate}
\end{lemma}

\begin{proof}
(a) Let $E'$ be the set of those $z$ with $f(\{z\})<f(\emptyset)$, and let $S_t$ contain each element of $E'$ independently with probability $t$. The function $q(t)=\E f(S_t)=\sum_{T\subseteq E'}c(T)\,t^{\abs T}$ is a polynomial of degree at most $m$ with values in $[0,1]$ on $[0,1]$. It has $q(0)=f(\emptyset)$ and $q'(0)=\sum_{z\in E'}(f(\{z\})-f(\emptyset))$. Lemma~\ref{lem:endpoint}(a) gives the first bound, and the second is the first for $1-f$.

(b) For a deterministic procedure let $J$ be the set of elements that it inspects when $S=\emptyset$, so that $\abs J\le m$. If $z\notin J$, the procedure takes the same course for $S=\{z\}$ and gives the same exit. For such a procedure $f$ takes the values $0$ and $1$, and the two sums are at most $m f(\emptyset)$ and $m(1-f(\emptyset))$. The bounds survive averaging over procedures, because the left-hand sides are convex in $f$ and the right-hand sides are linear.
\end{proof}

The constant $m^2$ in (a) cannot be improved. For $f(S)=\frac12[1+T_m(1-2\abs S/\abs E)]$, with $T_m$ the Chebyshev polynomial, $f(\emptyset)=1$ and the first sum tends to $T_m'(1)=m^2$ as $\abs E\to\infty$.

\section{Bounded order is excluded}\label{sec:unbounded}

\subsection{One quantum}\label{sec:one}

Let $P_1$ and $P_{1k}$ be the probabilities of a fixed detector when only channel~1, or only channels~1 and~$k$, are open.

\begin{theorem}[One quantum]\label{thm:one}
\begin{enumerate}[label=(\alph*)]
\item Every description with at most $m$ inspections obeys
\begin{equation}
\sum_{k=2}^nP_{1k}\ \ge\ (n-1-m)\,P_1 .
\label{eq:one-inspect}
\end{equation}
\item Every description of order at most $m$ obeys
\begin{equation}
\sum_{k=2}^nP_{1k}\ \ge\ (n-1)\,P_1-m^2\sqrt{\pi_1P_1} .
\label{eq:one-order}
\end{equation}
\item For every $n\ge2$ and $0<\eta<1$ there is a quantum experiment with $P_1=\eta\pi_1>0$ and $P_{1k}=0$ for $k=2,\dots,n$. It has no description with $m\le n-2$ inspections, and no description of order $m$ if $m^2<(n-1)\sqrt\eta$.
\end{enumerate}
\end{theorem}

\begin{proof}
Let $f(S)=\pi_1^{-1}\int_{k(\lambda)=1}\xi(b\,|\,S;\lambda)\,d\mu$ be the probability that a quantum in channel~1 reaches the detector when the other open channels are those in $S\subseteq\{2,\dots,n\}$. Then $P_1=\pi_1f(\emptyset)$ and $P_{1k}\ge\pi_1f(\{k\})$, because the quanta of channel~$k$ contribute nonnegatively. Averaging preserves the order, so $f$ has order at most $m$ in case (b), and Lemma~\ref{lem:influence}(a) gives
\begin{equation}
\sum_kP_{1k}\ \ge\ \pi_1\sum_kf(\{k\})\ \ge\ \pi_1\bigl[(n-1)f(\emptyset)-m^2\sqrt{f(\emptyset)}\bigr].
\end{equation}
This is \eqref{eq:one-order}. In case (a) Lemma~\ref{lem:influence}(b) replaces $m^2\sqrt{f(\emptyset)}$ by $m f(\emptyset)$.

For (c) let one row of $W$ be $W_{b1}=\sqrt\eta$ and $W_{bk}=\sqrt{(1-\eta)/(n-1)}$ for $k\ge2$, which has norm one. Let $\psi_1=-c/\sqrt\eta$ and $\psi_k=c\sqrt{(n-1)/(1-\eta)}$, with $c>0$ fixed by normalisation. Then $A_1=-c$ and $A_k=c$ for $k\ge2$, so that $P_1=c^2=\eta\pi_1$ and $P_{1k}=0$. Inequality \eqref{eq:one-inspect} fails if $m<n-1$, and \eqref{eq:one-order} fails if $(n-1)\eta>m^2\sqrt\eta$.
\end{proof}

Part (a) is elementary. A quantum that reaches the detector if channel~1 is alone, and never if exactly one other channel is open, has to look at all of them, so $n-1$ inspections are necessary and sufficient for these data. Part (b) concerns responses that may depend on all channels but have low order. The response has to tell the empty set of other open channels from a single open channel, as the OR function does, and it is known that the degree of such a function grows as the square root of the number of variables \cite{NisanSzegedy1994}.

Order $m$ is excluded with $n=m^2+2$ channels if $\eta$ is close enough to one, that is $\sqrt\eta>m^2/(m^2+1)$. It is also excluded for a uniform beam, $\psi_k=1/\sqrt n$, and a detector with the amplitudes $(-1,1,\dots,1)/\sqrt n$: there $\eta=1/n$, and the condition is $n-1>m^2\sqrt n$.

For $n=3$ and $m=1$ inequality \eqref{eq:one-inspect} reads $P_1\le P_{12}+P_{13}$, which is the example of the introduction with the middle channel numbered~1. For $A_k=-A_1$ and visibility $V$ we have $P_{1k}=2(1-V)P_1$, and \eqref{eq:one-inspect} is violated if
\begin{equation}
V>\frac12\Bigl(1+\frac m{n-1}\Bigr).
\label{eq:visibility}
\end{equation}
The test becomes more tolerant of noise as the number of channels grows.

\subsection{Bosons}\label{sec:bosons}

The \emph{Sylvester interferometer} has $K=2^\nu$ in-channels and out-channels, both labelled by vectors of $\FF^\nu$, and the amplitudes
\begin{equation}
U_{ba}=2^{-\nu/2}(-1)^{a\cdot b},\qquad a\cdot b=\sum_ia_ib_i\in\FF .
\label{eq:sylvester}
\end{equation}
For $\nu=1$ it is the balanced beam splitter and for $\nu=2$ the balanced four-port. Its suppression laws are known \cite{Crespi2015,Dittel2018a,Dittel2018b,Viggianiello2018}. Let $e_x$ denote the exit of the quantum from in-channel $x$. For three distinct in-channels $x,y,z$ we say that two exits $b,b'$ belong to the same \emph{class} if
\begin{equation}
(x+y)\cdot(b+b')=(x+z)\cdot(b+b')=0 ;
\end{equation}
then also $(y+z)\cdot(b+b')=0$. There are four classes, because $x+y$ and $x+z$ are linearly independent. For $\nu=2$ each class is a single out-channel.

\begin{lemma}[Exit rules]\label{lem:rules}
\begin{enumerate}[label=(\alph*)]
\item If two quanta enter $x\ne y$, their exits satisfy, with certainty, $(x+y)\cdot(e_x+e_y)=0$ for bosons and $(x+y)\cdot(e_x+e_y)=1$ for fermions.
\item If three bosons enter distinct in-channels, exactly two of the three exits belong to the same class with probability $3/8$.
\item If three exits $e_x,e_y,e_z$ satisfy the boson rule of (a) for all three pairs, it is impossible that exactly two of them belong to the same class.
\end{enumerate}
\end{lemma}

\begin{proof}
(a) For exits $b,b'$ the amplitude is proportional to
\begin{equation}
(-1)^{x\cdot b+y\cdot b'}\pm(-1)^{x\cdot b'+y\cdot b}=(-1)^{x\cdot b+y\cdot b'}\bigl[1\pm(-1)^{(x+y)\cdot(b+b')}\bigr].
\end{equation}

(b) Put $\alpha=x+z$ and $\beta=y+z$. For exits $b_1,b_2,b_3$ the sum over the six assignments is, up to a common sign, $\sum_\sigma(-1)^{\alpha\cdot b_{\sigma1}+\beta\cdot b_{\sigma2}}$. It depends only on the classes of the exits. The probability of an ordered triple of classes, each of $2^{\nu-2}$ exits, is the square of this sum divided by $3!\cdot2^6$. Let two exits lie in one class and the third in a class that differs from it by $d\neq0$, where $d$ is given by the bits $\alpha\cdot(b+b')$ and $\beta\cdot(b+b')$. The sum equals $\pm2\,[1+(-1)^{\alpha\cdot(b+b')}+(-1)^{\beta\cdot(b+b')}]=\pm2$ for each of the three possible $d$. There are $4\cdot3$ choices of the two classes and $3$ orderings, which gives the probability $36\cdot4/(6\cdot64)=3/8$.

(c) Let $e_x$ and $e_y$ belong to one class and $e_z$ to another, and put $d=e_x+e_z$. The rule for $x,z$ gives $(x+z)\cdot d=0$. The rule for $y,z$ gives $(y+z)\cdot(e_y+e_z)=0$, and because $e_x$ and $e_y$ belong to the same class this equals $(y+z)\cdot d$. Then $(x+y)\cdot d=0$ as well, so $e_x$ and $e_z$ belong to the same class, a contradiction. The other two cases follow by renaming.
\end{proof}

The rule in (a) and the classes in (b) refer to unordered exits, so they can be checked on count patterns. Let $X\subseteq\FF^\nu$ be a set of $N\ge3$ in-channels. For a pair $\{x,y\}\subseteq X$ let $F_{xy}$ be the probability, with two active sources, that the counts violate the boson rule (a). For a triple $T\subseteq X$ let $G_T$ be the probability, with three active sources, that exactly two exits belong to the same class. Let $\Fbar$ and $\Gbar$ be the averages over all pairs and over all triples.

\begin{theorem}[Bosons]\label{thm:bosons}
Let a hidden description reproduce the statistics of all contexts with two or three active sources in $X$. Then the following inequalities hold.
\begin{enumerate}[label=(\alph*)]
\item At order at most $m$: $\displaystyle\ \Gbar\le3\Fbar+\frac{6m^2}{N-2}\bigl(1+\sqrt{\Fbar}\,\bigr)$.
\item With at most $m$ inspections: $\displaystyle\ \Gbar\le3\Fbar+\frac{6m}{N-1}$.
\item At order at most one: $\displaystyle\ \Gbar\le3\Fbar+\frac{3\cdot2^\nu}{(N-1)(N-2)}$.
\end{enumerate}
Quantum theory gives $\Fbar=0$ and $\Gbar=3/8$ for bosons and every choice of $X$. Hence order $m$ is excluded if $N\ge16m^2+3$, $m$ inspections are excluded if $N\ge16m+2$, and order one is excluded if $(N-1)(N-2)>2^{\nu+3}$.
\end{theorem}

\begin{proof}
Fix $\lambda$. For distinct $x,y\in X$ and $S\subseteq X\setminus\{x,y\}$ let $u_{xy}(S)$ be the probability of $(x+y)\cdot e_x=1$ in the context $\{x,y\}\cup S$. Since exits are independent at fixed $\lambda$, the rule for $x,y$ is violated in this context with probability
\begin{equation}
\varphi_{xy}(S)=\varphi\bigl(u_{xy}(S),u_{yx}(S)\bigr),\qquad\varphi(u,v)=u+v-2uv .
\end{equation}
By Lemma~\ref{lem:rules}(c), if exactly two exits of a triple belong to the same class, at least one of the three pair rules is violated in that context. Therefore
\begin{equation}
G_T(\lambda)\le\varphi_{xy}(\{z\})+\varphi_{xz}(\{y\})+\varphi_{yz}(\{x\}),\qquad T=\{x,y,z\}.
\label{eq:triple}
\end{equation}
From $\varphi(u,v)-\varphi(u_0,v_0)=(u-u_0)(1-2v)+(v-v_0)(1-2u_0)$ we get
\begin{equation}
\varphi_{xy}(\{z\})\le\varphi_{xy}(\emptyset)+\delta_{xy}(z)+\delta_{yx}(z),\qquad\delta_{xy}(z)=\abs{u_{xy}(\{z\})-u_{xy}(\emptyset)} .
\label{eq:compare}
\end{equation}

(a) As a function of $S$, $u_{xy}$ has order at most $m$ and values in $[0,1]$. Write $u_0=u_{xy}(\emptyset)$, $v_0=u_{yx}(\emptyset)$ and $\varphi_0=\varphi_{xy}(\emptyset)$. Replacing $u,v$ by $1-u,1-v$ changes neither $\varphi$ nor the $\delta$'s, so we may assume $u_0+v_0\le1$. Then $\varphi_0\ge(u_0+v_0)-\frac12(u_0+v_0)^2\ge\frac12(u_0+v_0)$, and Lemma~\ref{lem:influence}(a) gives
\begin{equation}
\sum_z\bigl[\delta_{xy}(z)+\delta_{yx}(z)\bigr]\le m^2\bigl(2+\sqrt{u_0}+\sqrt{v_0}\bigr)\le2m^2\bigl(1+\sqrt{\varphi_0}\bigr),
\end{equation}
because $\sqrt{u_0}+\sqrt{v_0}\le\sqrt{2(u_0+v_0)}\le2\sqrt{\varphi_0}$. Summing \eqref{eq:triple} over all triples, each pair occurs with $N-2$ partners, so
\begin{equation}
\sum_TG_T(\lambda)\le\sum_{\{x,y\}}\Bigl[(N-2)\,\varphi_{xy}(\emptyset)+2m^2\bigl(1+\sqrt{\varphi_{xy}(\emptyset)}\,\bigr)\Bigr].
\end{equation}
The average of $\varphi_{xy}(\emptyset)$ over $\lambda$ is $F_{xy}$. Averaging over $\lambda$ and over the pairs, with Jensen's inequality for the square root, and using $\binom N3=\frac{N-2}3\binom N2$, we obtain (a).

(b) Now each exit is a function of $\lambda$ and the context, and $\delta_{xy}(z)\in\{0,1\}$. Fix $x$ and let $J$ be the set of sources that the quantum from $x$ inspects when no other source is active, with $j=\abs J\le m$. If $y\notin J$, its procedure takes the same course in the context $\{x,y\}$ as when it is alone, and adding $z$ can change the exit only if $z\in J$. If $y\in J$, its procedure in the context $\{x,y\}$ inspects $y$ and at most $m-1$ further sources, and only these can change the exit. Hence $\sum_{y,z}\delta_{xy}(z)\le j(N-1-j)+j(m-1)$, which is at most $m(N-2)$ for $j\le m\le N-2$. For $m\ge N-1$ the bound $m(N-2)$ is trivial, since there are $(N-1)(N-2)$ terms. Summing over $x$ and dividing by $\binom N3$ gives (b).

(c) By Lemma~\ref{lem:inspect}(b) we may assume that each quantum inspects at most one source $i_x$. Its exit is $e^1_x$ if this source is active and $e^0_x$ if not. Then $\delta_{xy}(z)=1$ requires $z=i_x$, $y\ne i_x$ and $(x+y)\cdot(e^0_x+e^1_x)=1$. The last condition holds for no $y\in\FF^\nu$ or for exactly half of them. Hence $\sum_{y,z}\delta_{xy}(z)\le2^{\nu-1}$, and summing over $x$ and dividing by $\binom N3$ gives (c).

The quantum values are those of Lemma~\ref{lem:rules}.
\end{proof}

For $m=0$ inequality (a) reads $\Gbar\le3\Fbar$. Three bosons in the balanced four-port violate it already, since the three pair rules hold with certainty and exactly two of the three bosons leave together with probability $3/8$. For order one, all $16$ in-channels of the $16$-mode interferometer suffice, and so do any $13$ of them. In every run only two or three sources are active.

Inequality (c) is sharp at $\Fbar=0$. For $X=\FF^\nu$ with $\nu\ge3$, divide the in-channels into the cosets of a two-dimensional subspace, arrange each coset in a cycle, and let $d\ne0$ be orthogonal to the subspace. Let every quantum take the exit $d$ if the next source of its cycle is active and the exit $0$ if not. Then $\Fbar=0$, and exactly two exits belong to the same class in the $2^{2\nu-1}$ triples $\{x,x',y\}$ in which $x'$ follows $x$ and $(x+y)\cdot d=1$. Therefore $\Gbar$ is equal to the right-hand side of (c).

\subsection{Fermions}\label{sec:fermions}

For fermions the pair rule alone is in conflict with order zero. An exit assignment $x\mapsto e_x$ on $X\subseteq\FF^\nu$ \emph{satisfies} the pair $\{x,y\}$ if $(x+y)\cdot(e_x+e_y)=1$.

\begin{lemma}\label{lem:clique}
Let $r_\nu=2\nu+2$ for $\nu\equiv3$, $r_\nu=2\nu+1$ for $\nu\equiv0$, and $r_\nu=2\nu$ for $\nu\equiv1,2\pmod4$. No exit assignment satisfies all pairs of a set of more than $r_\nu$ in-channels.
\end{lemma}

\begin{proof}
Let all pairs of a set $Y$ of $M+1$ in-channels be satisfied. For $v=(x,e)\in\FF^{2\nu}$ put $Q(v)=x\cdot e$. This is a quadratic form with the nondegenerate alternating polar form $\beta(v,v')=Q(v+v')+Q(v)+Q(v')$. Fix $x_0\in Y$ and let $w_1,\dots,w_M$ be the vectors $(x,e_x)+(x_0,e_{x_0})$ for the other $x\in Y$. Because all pairs are satisfied, $Q(w_i)=1$ and $Q(w_i+w_j)=1$, hence $\beta(w_i,w_j)=1$ for $i\ne j$ and $\beta(w_i,w_i)=0$. The Gram matrix of $w_1,\dots,w_M$ is the all-ones matrix plus the identity. Over $\FF$ its rank is $M$ if $M$ is even and $M-1$ if $M$ is odd. The rank is at most $2\nu$, so $M\le2\nu+1$.

Let $M=2\nu$. Then $w_1,\dots,w_{2\nu}$ is a basis, and $Q\bigl(\sum_{i\in I}w_i\bigr)=\abs I+\binom{\abs I}2=\binom{\abs I+1}2$ in $\FF$, which vanishes if and only if $\abs I\equiv0,3\pmod4$. The number of zeros of $Q$ is therefore $\sum_{i\equiv0,3\,(4)}\binom{2\nu}i=2^{2\nu-1}+2^{\nu-1}\bigl(\cos\frac{\pi\nu}2-\sin\frac{\pi\nu}2\bigr)$. On the other hand, $x\cdot e=0$ has $2^\nu+(2^\nu-1)2^{\nu-1}=2^{2\nu-1}+2^{\nu-1}$ solutions. Hence $\nu\equiv0,3\pmod4$. For $\nu\equiv1,2$ this excludes $M=2\nu$, and with it $M=2\nu+1$, since one in-channel can be omitted.

Let $M=2\nu+1$. The Gram matrix has rank $2\nu$, so the $w_i$ span the space. The sum $s=\sum_iw_i$ satisfies $\beta(s,w_j)=2\nu=0$ for all $j$, so $s=0$. Then $0=Q(s)=\binom{2\nu+2}2=(\nu+1)(2\nu+1)$ in $\FF$, and $\nu$ is odd. This excludes $M=2\nu+1$ for $\nu\equiv0\pmod4$.
\end{proof}

Let $X$ be a set of $N\geq2$ in-channels, let $F_{xy}$ be the probability, with two active sources, that the counts violate the fermion rule, and let $\Fbar$ be its average over all pairs.

\begin{theorem}[Fermions]\label{thm:fermions}
Let a hidden description reproduce the statistics of all contexts with two active sources in $X$.
\begin{enumerate}[label=(\alph*)]
\item With at most $m\ge0$ inspections, where $m=0$ is order zero,
\begin{equation}
\Fbar\ \ge\ \frac1{N-1}\Bigl(\frac N{r_\nu}-1-2m\Bigr).
\label{eq:fermion}
\end{equation}
\item At order at most $m\ge1$, and for $N\ge2r_\nu$,
\begin{equation}
\sqrt{\Fbar}\ \ge\ \frac1{\sqrt{2r_\nu}}-2m\,\arcsin\sqrt{\frac{2r_\nu}N}\,.
\label{eq:fermion-order}
\end{equation}
\end{enumerate}
Quantum theory gives $\Fbar=0$ for fermions. Hence order zero is excluded if $N>r_\nu$, $m$ inspections are excluded if $N>(1+2m)\,r_\nu$, and order $m\ge1$ is excluded if $N\ge17\,m^2r_\nu^2$.
\end{theorem}

\begin{proof}
For an exit assignment on a set $A\subseteq X$ consider the graph on $A$ whose edges are the satisfied pairs. By Lemma~\ref{lem:clique} it has no complete subgraph with more than $r_\nu$ vertices. By Tur\'an's theorem \cite{Bollobas1998} it has at most $(1-1/r_\nu)\abs A^2/2$ edges. Hence every assignment on $A$ leaves at least
\begin{equation}
\frac{\abs A}2\Bigl(\frac{\abs A}{r_\nu}-1\Bigr)
\label{eq:turan}
\end{equation}
pairs unsatisfied. Fix $\lambda$.

(a) By the proof of Lemma~\ref{lem:inspect}(b), a description of order zero can be turned into one without inspections. Let $e_x$ be the exit of the quantum from $x$ if no other source is active. In the context $\{x,y\}$ its exit can differ from $e_x$ only if $y$ is among the at most $m$ sources that it inspects when it is alone. So at most $Nm$ pairs have an exit in the context $\{x,y\}$ that differs from the assignment $e$. All other pairs that $e$ leaves unsatisfied violate the rule in the context $\{x,y\}$. By \eqref{eq:turan} with $A=X$, the number of violated rules is at least $\frac N2(\frac N{r_\nu}-1)-Nm$. Averaging over $\lambda$ and dividing by $\binom N2$ gives (a).

(b) For $S\subseteq X\setminus\{x,y\}$ let $\varphi_{xy}(S)$ be the probability that the rule for $x,y$ is violated in the context $\{x,y\}\cup S$. It equals $1-u-v+2uv$, where $u$ and $v$ are the probabilities of $(x+y)\cdot e_x=1$ and of $(x+y)\cdot e_y=1$ in this context. Both have order at most $m$, so $\varphi_{xy}$ has order at most $2m$. Let $A_t$ contain each element of $X$ independently with probability $t$. The mean number of violated rules in the context $A_t$ is $\binom N2t^2h(t)$, where $h(t)$ is the average over all pairs of $\E\varphi_{xy}(S_t)$, with $S_t$ a random subset of $X\setminus\{x,y\}$ of the same kind. The function $h$ is a polynomial of degree at most $2m$ with values in $[0,1]$ on $[0,1]$, and $h(0)=\Fbar(\lambda)$ is the average of $\varphi_{xy}(\emptyset)$. By \eqref{eq:turan}, with $\E\abs{A_t}=Nt$ and $\E\abs{A_t}^2=N^2t^2+Nt(1-t)$,
\begin{equation}
h(t)\ \ge\ \frac{Nt+1-t-r_\nu}{r_\nu(N-1)\,t}.
\end{equation}
At $t=2r_\nu/N\le1$ the numerator is at least $r_\nu$ and the denominator at most $2r_\nu^2$, so $h(t)\ge1/(2r_\nu)$. Lemma~\ref{lem:endpoint}(b) for the degree $2m$ gives $\sqrt{h(t)}\le\sqrt{h(0)}+2m\arcsin\sqrt t$. Hence $\sqrt{\Fbar(\lambda)}$ is at least the right-hand side of \eqref{eq:fermion-order} for every $\lambda$, and the same holds for $\sqrt{\Fbar}$.

The quantum value is Lemma~\ref{lem:rules}(a). For the last statement put $\delta=1/(2m\sqrt{2r_\nu})$, which is at most $\frac14$. The right-hand side of \eqref{eq:fermion-order} is positive if $\sqrt{2r_\nu/N}<\sin\delta$. Since $\sin\delta>0.989\,\delta$ for $0<\delta\le\frac14$, this holds if $N\ge17\,m^2r_\nu^2$, because $2r_\nu/(0.989\,\delta)^2<16.4\,m^2r_\nu^2$.
\end{proof}

At order zero no inequality is needed. If all pair rules hold with certainty, the exits at almost every hidden state satisfy all pairs, and Lemma~\ref{lem:clique} excludes this by parity. The bound $r_\nu$ is attained for $\nu\le4$ (complete search, Appendix~\ref{app:anc}). The smallest interferometer to which the argument applies has $16$ channels, $\nu=4$ and $r_4=9$: ten sources are enough. With all sixteen in-channels, at least $7$ of the $120$ pairs are unsatisfied, because a graph with $16$ vertices and no complete subgraph on ten vertices has at most $113$ edges, and every description of order zero has $\Fbar\ge7/120\approx0.058$. One inspection, and with it order one, is excluded for $31$ or more of the $32$ in-channels at $\nu=5$, where $r_5=10$. Since $r_\nu$ grows only as the logarithm of the number of channels, every order $m$ is excluded for sufficiently large $\nu$.

\subsection{The square root is optimal}\label{sec:sqrt}

The number of quanta per run is bounded in Theorems~\ref{thm:one}--\ref{thm:fermions}. For such data the order never has to grow faster than the square root of the number of channels.

\begin{proposition}\label{prop:sqrt}
For every $r\ge1$ there is a constant $C_r$ with the following property. If only configurations with at most $r$ open channels, or at most $r$ active sources, are tested, then all data on $n$ channels, or $N$ sources, have a hidden description of order at most $C_r\sqrt n$, or $C_r\sqrt N$.
\end{proposition}

The proof, in Appendix~\ref{app:sqrt}, extends an arbitrary description of the tested configurations to all others by polynomials of low degree that form a partition of unity. With Theorem~\ref{thm:one}(c) at fixed $\eta$, and with Theorem~\ref{thm:bosons}, it follows that the hidden interference order of those data grows as $\sqrt n$ and $\sqrt N$, up to constant factors. For fermions Theorem~\ref{thm:fermions}(b) gives a lower bound proportional to $\sqrt N/\nu$, so that the growth is the same up to a logarithmic factor. The number of inspections grows linearly in the first two cases, since $n-1$ and $N-1$ always suffice.

\section{Exact results at small order}\label{sec:exact}

\subsection{Order one for one quantum}\label{sec:flow}

For one quantum and a fixed detector let
\begin{equation}
\zeta_k(S)=\int_{k(\lambda)=k}\xi(b\,|\,S;\lambda)\,d\mu,\qquad S\subseteq[n]\setminus\{k\},
\end{equation}
be the \emph{rate} of channel $k$, the probability that the quantum takes channel $k$ and is detected if the other open channels are those in $S$. The rates satisfy
\begin{equation}
0\le\zeta_k(S)\le\pi_k,\qquad\sum_{k\in S}\zeta_k(S\setminus\{k\})=P_S .
\label{eq:rates}
\end{equation}
Conversely, rates of order at most $m$ with these properties define a description of order at most $m$ for the two outcomes ``detected'' and ``not detected'', with $\xi(b\,|\,S;\lambda)=\zeta_{k(\lambda)}(S)/\pi_{k(\lambda)}$. In this section we study the rates.

The rates connect the observed order with the hidden one. Let $c_k$ and $c$ be the coefficients \eqref{eq:moebius} of $\zeta_k$ and of $S\mapsto P_S$. The sum rule in \eqref{eq:rates} and the uniqueness of the expansion give
\begin{equation}
c(T)=\sum_{k\in T}c_k(T\setminus\{k\})\qquad\text{for every nonempty set $T$ of channels}.
\label{eq:cancel}
\end{equation}
Rates of order $m$ therefore give data of order at most $m+1$, and an observed interference term of three channels would exclude order one at once. For quantum data $c(T)=0$ if $T$ has three or more channels. The hidden joint terms of order two and higher then cancel exactly between the channels and leave no trace in the detection probabilities. Only the bounds in \eqref{eq:rates} can show that such terms are needed.

\begin{theorem}[Order one]\label{thm:flow}
\begin{enumerate}[label=(\alph*)]
\item For a fixed detector, rates of order at most one that satisfy \eqref{eq:rates} exist if and only if, for every set $\Omega$ of channels,
\begin{equation}
\sum_{\{j,k\}\subseteq\Omega,\ I_{jk}<0}\abs{I_{jk}}\le\sum_{k\in\Omega}q_k
\qquad\text{and}\qquad
\sum_{\{j,k\}\subseteq\Omega,\ I_{jk}>0}I_{jk}\le\sum_{k\in\Omega}(\pi_k-q_k).
\label{eq:flow}
\end{equation}
\item The experiment with all its detectors has a description of order at most one if and only if the first inequality in \eqref{eq:flow} holds for every detector and every set $\Omega$.
\end{enumerate}
\end{theorem}

\begin{proof}
(a) Rates of order one have the form $\zeta_k(S)=q_k+\sum_{j\in S}\beta_{kj}$, because $\zeta_k(\emptyset)=P_{\{k\}}=q_k$. By \eqref{eq:pairwise} the sum rule holds for all $S$ if and only if $\beta_{jk}+\beta_{kj}=I_{jk}$ for all pairs. The bounds hold for all $S$ if and only if $\sum_j\beta_{kj}^-\le q_k$ and $\sum_j\beta_{kj}^+\le\pi_k-q_k$ for every $k$, where $\beta^\pm=\max(\pm\beta,0)$. If $\beta_{jk}$ and $\beta_{kj}$ have opposite signs, replacing them by $I_{jk}$ and $0$, in the order that keeps the sign of the larger one, reduces a positive part and a negative part. We may therefore assume that both have the sign of $I_{jk}$. The problem then decouples into two transport problems. In the first, every pair with $I_{jk}<0$ sends the weight $\abs{I_{jk}}$ to its two channels, whose capacities are $q_k$. By the max-flow min-cut theorem this is possible if and only if the total weight of every set of such pairs is at most the total capacity of the channels that occur in it, and it is enough to consider all negative pairs inside a set $\Omega$. The second problem is the same for the positive pairs and the capacities $\pi_k-q_k$.

(b) A description of order one has rates that satisfy \eqref{eq:rates} for every detector, so the first inequality is necessary by (a). For the converse we mark the quantities of detector $b$ by an upper index. If the inequality holds, the first transport problem has for every $b$ a solution $s^b_{kj}\ge0$ for the pairs with $I^b_{jk}<0$, where $s^b_{jk}+s^b_{kj}=\abs{I^b_{jk}}$ and $\sum_js^b_{kj}\le q^b_k$. Put $\beta^b_{kj}=-s^b_{kj}$ for these pairs and $s_{kj}=\sum_bs^b_{kj}$. The columns of $W$ are orthogonal, so $\sum_bI^b_{jk}=0$, and $s_{jk}+s_{kj}$ is the sum of the positive $I^b_{jk}$. For $I^b_{jk}>0$ put $\beta^b_{kj}=I^b_{jk}\,s_{kj}/(s_{jk}+s_{kj})$. Then $\beta^b_{jk}+\beta^b_{kj}=I^b_{jk}$ and $\sum_b\beta^b_{kj}=0$. The rates $\zeta^b_k(S)=q^b_k+\sum_{j\in S}\beta^b_{kj}$ are nonnegative, satisfy the sum rule and add up to $\sum_bq^b_k=\pi_k$. They define the description $\xi(b\,|\,S;\lambda)=\zeta^b_{k(\lambda)}(S)/\pi_{k(\lambda)}$.
\end{proof}

Part (b) also holds with reduced visibility, which multiplies all $I^b_{jk}$ by the same factor.

For three channels the first inequality in \eqref{eq:flow} is equivalent to
\begin{equation}
P_{\{j\}}\le P_{\{i,j\}}+P_{\{j,k\}}\qquad\text{for each of the three choices of the middle channel }j .
\label{eq:three}
\end{equation}
Two negative terms share a channel $j$, and for them the first inequality in \eqref{eq:flow} with all three channels in $\Omega$ is \eqref{eq:three}. One negative term cannot violate it, because $P_{\{j,k\}}\ge0$, and three cannot, because $P_{\{1,2,3\}}\ge0$. If $I_{ij}$ and $I_{jk}$ are not both negative, \eqref{eq:three} is trivial. Applied to every detector and every middle channel, inequality \eqref{eq:one-inspect} with $n=3$ and $m=1$ is therefore a complete criterion for order one in experiments with three channels. For the amplitudes $(1,-1,1)$ with visibility $V$ it reads $4V\le3$.

\subsection{Detectors of arbitrarily small efficiency}\label{sec:weak}

Theorem~\ref{thm:one}(b) uses the bound $\zeta_1\le\pi_1$ and loses its force if the detector registers only a small fraction $\eta$ of the quanta of channel~1. With ``detected'' and ``not detected'' as the only outcomes, the data of Theorem~\ref{thm:one}(c) then have a description of order two for every $n$: for $q=c^2$ take $\zeta_1(S)=q(1-\abs S)^2$, and let $\zeta_k(S)$ for $k\ge2$ be $q\,(1+\abs S)$ if channel~1 is closed and zero if it is open. This is admissible if $\eta(n-2)^2\le1$, because then $\zeta_1\le q\max(1,(n-2)^2)\le q/\eta=\pi_1$ and $\zeta_k\le q(n-1)\le q(n-1)/(1-\eta)=\pi_k$ for $k\ge2$. For $n\ge4$ the data violate \eqref{eq:one-inspect} with $m=2$, so they have a description of order two but none with two inspections. Other amplitudes exclude every order from $\zeta_k\ge0$ alone, however small the efficiency.

\begin{theorem}[Two classes of channels]\label{thm:two}
Let $p$ channels have amplitude $c$ and $p'$ channels amplitude $-xc$, with $0<x\le1$. Nonnegative rates of order at most $m\geq1$ that satisfy the sum rule in \eqref{eq:rates} exist if and only if there is a polynomial $g(u,v)$ of total degree at most $m-1$ with
\begin{equation}
2x-x^2\,\frac vu\ \le\ g(u,v)\ \le\ \frac uv\qquad(u=1,\dots,p;\ v=1,\dots,p').
\label{eq:g}
\end{equation}
The rates can then be chosen at most $c^2\max(p,xp')^2$, so that they obey $\zeta_k\le\pi_k$ if the detector is weak enough.
\end{theorem}

\begin{proof}
Put $c=1$. The conditions on the rates are preserved by permutations within the two classes and by averaging over them. We may therefore assume that the rate of a channel of the first class is $\zeta(a,b)$ if $a$ other channels of the first class and $b$ of the second are open, and that of a channel of the second class is $\zeta'(a,b)$ if $a$ other channels of the second class and $b$ of the first are open. The average of $\prod_{i\in T}x_i$ over all sets with given $a,b$ is a polynomial of degree $\abs T$ in $(a,b)$, so $\zeta$ and $\zeta'$ are polynomials of total degree at most $m$. The sum rule reads
\begin{equation}
u\,\zeta(u-1,v)+v\,\zeta'(v-1,u)=(u-xv)^2\qquad(0\le u\le p,\ 0\le v\le p').
\label{eq:sumrule}
\end{equation}
For $v=0$ it gives $\zeta(u-1,0)=u$ for $u=1,\dots,p$. Expand $\zeta(u-1,v)=\sum_{s,t}c_{st}\binom{u-1}s\binom vt$ with $s\le p-1$ and $s+t\le m$. The terms with $t=0$ add up to $u$, so that
\begin{equation}
g(u,v)=\frac{u-\zeta(u-1,v)}v=-\sum_{t\ge1}\frac{c_{st}}t\binom{u-1}s\binom{v-1}{t-1}
\end{equation}
is a polynomial of total degree at most $m-1$. For $u,v\ge1$ we have $\zeta(u-1,v)=u-v\,g$, and \eqref{eq:sumrule} gives $\zeta'(v-1,u)=x^2v-2xu+u\,g$. The two rates are nonnegative if and only if \eqref{eq:g} holds. Conversely, given $g$, these two formulas define polynomials of degree at most $m$ that satisfy \eqref{eq:sumrule}. For $v=0$ and $u=0$ they give the nonnegative values $u$ and $x^2v$. By \eqref{eq:g} the rates are at most $(u-xv)^2/u$ and $(u-xv)^2/v$, which gives the last statement.
\end{proof}

A polynomial of degree at most $m-1$ satisfies linear identities between its values on suitable grid points, and an identity that contradicts \eqref{eq:g} excludes order $m$. Two examples can be checked by hand.
\begin{itemize}
\item \emph{Order two, five channels} ($p=2$, $p'=3$, $x=2/3$). Every affine function satisfies $g(1,1)+g(2,3)=g(1,2)+g(2,2)$. By \eqref{eq:g} the left-hand side is at least $\frac89+\frac23=\frac{14}9$ and the right-hand side is at most $\frac12+1=\frac32$.
\item \emph{Order three, nine channels} ($p=3$, $p'=6$, $x=3/5$). Every polynomial of degree at most two satisfies $g(1,1)+2g(2,4)+g(3,5)=g(1,2)+2g(2,3)+g(3,6)$. The left-hand side is at least $\frac{21}{25}+\frac{24}{25}+\frac35=\frac{12}5$ and the right-hand side is at most $\frac12+\frac43+\frac12=\frac73$.
\end{itemize}
Table~\ref{tab:small} lists further instances with exact certificates. With visibility $V$ the bounds in \eqref{eq:g} become $2xV-[Vx^2v+(1-V)x^2]/u\le g\le[Vu+1-V]/v$, by the same derivation.

The first two entries of the table have the smallest possible number of channels. Two channels have order at most one and three channels order at most two. For four channels the following holds.

\begin{proposition}[Four channels]\label{prop:four}
For four channels and a fixed detector, nonnegative rates of order at most two that satisfy the sum rule in \eqref{eq:rates} always exist, also with reduced coherence between the channels.
\end{proposition}

The proof is in Appendix~\ref{app:balanced}. None of these rates exceeds the largest of the probabilities $P_S$, so that the bounds $\zeta_k\le\pi_k$ hold as well if the detector is weak enough.

For equal numbers of channels with amplitudes $c$ and $-c$ the problem reduces to one variable.

\begin{theorem}[Balanced family]\label{thm:balanced}
Let $p\ge2$ channels have amplitude $c$ and $p$ channels amplitude $-c$.
\begin{enumerate}[label=(\alph*)]
\item For $m\ge2$, nonnegative rates of order at most $m$ that satisfy the sum rule exist if and only if there is a real polynomial $\kappa$ of degree at most $m-2$ with
\begin{equation}
\frac1{t+1}\le\kappa(t)\le\frac1t\qquad(t=1,\dots,p-1).
\label{eq:kappa}
\end{equation}
\item They do not exist if $p\ge2m^2+1$.
\item They exist if $m=2k-1\ge3$ and $p-1\le k^2/2$.
\end{enumerate}
Hence the smallest order $m^*$ for which such rates exist satisfies
\begin{equation}
\sqrt{(p-1)/2}\ <\ m^*\ \le\ 2\,\Bigl\lceil\sqrt{2(p-1)}\,\Bigr\rceil-1 .
\label{eq:mstar}
\end{equation}
\end{theorem}

\begin{proof}[Proof of (a)]
If $m\ge p$, the polynomial of degree at most $p-2$ that equals $1/t$ at $t=1,\dots,p-1$ satisfies \eqref{eq:kappa}, and it remains to prove the ``if'' part. Let $m<p$ and let rates of order $m$ be given. Exchanging the two classes turns all amplitudes into their negatives and leaves the data unchanged. By averaging we may assume $\zeta'=\zeta$ in the proof of Theorem~\ref{thm:two}. The two formulas for the rates then give $g(v,u)=\bigl(v-\zeta(v-1,u)\bigr)/u=2-g(u,v)$ for $1\le u,v\le p$. The polynomial $g(u,v)+g(v,u)-2$ has degree less than $p$ and vanishes on this grid, so it vanishes identically. Hence $g-1$ is antisymmetric, and $g(u,v)=1+(u-v)\,\rho(u,v)$ with a symmetric polynomial $\rho$ of total degree at most $m-2$. For $x=1$, \eqref{eq:g} is equivalent to
\begin{equation}
\frac1{\max(u,v)}\le\rho(u,v)\le\frac1{\min(u,v)}\qquad(u\ne v),
\label{eq:rho}
\end{equation}
and $\kappa(t)=\rho(t+1,t)$ satisfies \eqref{eq:kappa}.

Conversely, let $\kappa$ be given, let $\mathcal K$ be a polynomial with $\mathcal K(t+1)-\mathcal K(t)=\kappa(t)$, and put $\rho(u,v)=[\mathcal K(u)-\mathcal K(v)]/(u-v)$. This is a symmetric polynomial of total degree at most $m-2$. For integers $u>v$ it is the mean of $\kappa(v),\dots,\kappa(u-1)$ and lies between $1/u$ and $1/v$. So \eqref{eq:rho} holds, $g=1+(u-v)\rho$ satisfies \eqref{eq:g}, and Theorem~\ref{thm:two} gives the rates $\zeta(u-1,v)=(u-v)\,(1-v\,\rho(u,v))$ in units of $c^2$.
\end{proof}

\begin{figure}[t]
\centering
\includegraphics[width=\textwidth]{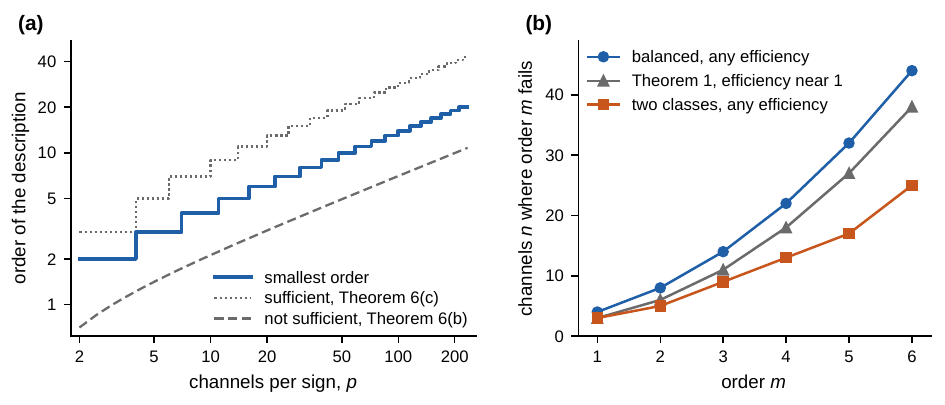}
\caption{Hidden order of one quantum. (a) Balanced family with $p$ channels of amplitude $+1$ and $p$ of amplitude $-1$: smallest order for which nonnegative rates exist (steps, exact), and the bounds of Theorem~\ref{thm:balanced}. (b) Number $n$ of channels at which order $m$ is known to fail. Circles: balanced family, exact within the family. Squares: two classes of channels, smallest found (Table~\ref{tab:small}). Both hold for every detector efficiency. Triangles: Theorem~\ref{thm:one}, for efficiencies close to one. The lines guide the eye.}
\label{fig:order}
\end{figure}

Parts (b) and (c) are proved in Appendix~\ref{app:balanced}. They rest on the substitution $a(t)=(t+1)(1-t\kappa(t))$, which turns \eqref{eq:kappa} into the condition that a polynomial $a$ of degree at most $m$ satisfies $a(-1)=0$, $a(0)=1$ and $0\le a(t)\le1$ at $t=1,\dots,p-1$. This is a one-sided form of the approximation problem that determines the approximate degree of the OR function \cite{NisanSzegedy1994}. It can be solved exactly in rational arithmetic. The smallest $p$ for which order $m$ fails is
\begin{equation}
p^*(m)=2,\,4,\,7,\,11,\,16,\,22,\,30,\,39,\,48,\,59,\,72,\,85,\,100,\,115,\,132,\,150,\,169,\,190,\,211,\,234
\label{eq:pstar}
\end{equation}
for $m=1,\dots,20$ (Fig.~\ref{fig:order}a). For $14\le m\le20$ the ratio $p^*(m)/m^2$ lies between $0.584$ and $0.587$. The first six numbers agree with $1+m(m+1)/2$ and the seventh does not.

\begin{table}[t]
\centering
\caption{Instances of two classes of channels that exclude order $m$ from nonnegativity alone. For every visibility $V>V^*$ there are no nonnegative rates of order $m$. The numbers $n$ in the left half are the smallest that we found in a scan over all $p,p'$ and all ratios $x\le1$ with denominators up to 13 (floating-point linear programs). For $m\le2$ they are the smallest possible for arbitrary amplitudes (Proposition~\ref{prop:four}); for $m\ge3$ smaller examples with other amplitudes are not excluded. The values $V^*$ are certified in exact arithmetic (Appendix~\ref{app:anc}).}
\label{tab:small}
\small
\begin{tabular}{@{}ccccc@{\hspace{3em}}ccc@{}}
\toprule
\multicolumn{5}{@{}l}{Fewest channels found} & \multicolumn{3}{@{}l}{Balanced, $x=1$, $p=p'$}\\
$m$ & $n$ & $(p,p')$ & $x$ & $V^*$ & $n$ & $p$ & $V^*$\\
\midrule
1 & 3 & $(1,2)$ & $1$ & $3/4=0.7500$ & 4 & 2 & $1/2=0.5000$\\
2 & 5 & $(2,3)$ & $2/3$ & $30/31=0.9677$ & 8 & 4 & $5/6=0.8333$\\
3 & 9 & $(3,6)$ & $3/5$ & $163/168=0.9702$ & 14 & 7 & $15/16=0.9375$\\
4 & 13 & $(6,7)$ & $4/5$ & $9581/9600=0.9980$ & 22 & 11 & $39/40=0.9750$\\
5 & 17 & $(6,11)$ & $3/5$ & $3686/3691=0.9986$ & 32 & 16 & $2139/2158=0.9912$\\
6 & 25 & $(9,16)$ & $3/5$ & $14717/14734=0.9988$ & 44 & 22 & $584/585=0.9983$\\
\bottomrule
\end{tabular}
\end{table}

\subsection{Two quanta and three bosons}\label{sec:fewquanta}

\begin{proposition}[Two quanta]\label{prop:pair}
Let two quanta enter a scatterer with single-quantum exit laws $p_1(b)=\abs{U_{b1}}^2$ and $p_2(b)=\abs{U_{b2}}^2$. The contexts $\{1\},\{2\},\{1,2\}$ have a description of order zero if and only if, for every set $B$ of out-channels,
\begin{equation}
P_{12}(\text{both exits in }B)\le p_1(B).
\label{eq:pair}
\end{equation}
Fermions always satisfy this. For bosons at a beam splitter with transmission $T$ it holds only for $T\in\{0,\frac12,1\}$.
\end{proposition}

\begin{proof}
A description of order zero defines a joint law of the two exits with marginals $p_1$ and $p_2$, whose unordered version is $P_{12}$. Conversely, such a joint law defines a description with $\lambda=(e_1,e_2)$. We have to divide the weight of every pattern $\{b,b'\}$ with $b\ne b'$ into a part in which quantum~1 takes $b$ and a part in which it takes $b'$, such that quantum~1 has the law $p_1$; quantum~2 then has the law $p_2$, because the mean counts are $p_1+p_2$. This is a transport problem with supplies $P_{12}(\{b,b'\})$ and demands $p_1(b)-P_{12}(\{b,b\})$, whose totals agree. It is solvable if and only if, for every $B$, the supply that can go only to $B$ does not exceed the demand of $B$, which is \eqref{eq:pair}. For fermions $P_{12}(\text{both in }B)=p_1(B)p_2(B)-\abs{\sum_{b\in B}\bar U_{b1}U_{b2}}^2\le p_1(B)$. For bosons at a beam splitter the probability of finding both in a given output is $2T(1-T)$, and $p_1$ takes the values $T$ and $1-T$.
\end{proof}

Order zero thus suffices for the Hong--Ou--Mandel effect at a balanced beam splitter \cite{HOM1987}, where one can let both bosons take the same randomly chosen exit, and it fails at every other splitting ratio with $0<T<1$.

\begin{proposition}[Three bosons]\label{prop:three}
Let three bosons enter distinct in-channels of the balanced four-port, \eqref{eq:sylvester} with $\nu=2$. The hidden interference order of the seven contexts is exactly one.
\end{proposition}

\begin{proof}
Order zero is excluded by Theorem~\ref{thm:bosons}(a) with $N=3$ and $m=0$. For order one we give a description. For in-channels $x\ne y$ let $s_{xy}$ be the nonzero vector of $\FF^2$ with $(x+y)\cdot s_{xy}=0$; by Lemma~\ref{lem:rules}(a) two bosons from $x$ and $y$ leave through equal exits or through exits that differ by $s_{xy}$, and a direct calculation gives both cases probability $1/2$. The hidden state consists of a uniformly random ordering $(i,j,k)$ of the three in-channels, a uniform vector $c\in\FF^2$, three fair bits $r,t,u$, and a vector $w\in\FF^2$. If $r=1$, $w$ is uniform. If $r=0$, $w=0$ with probability $3/4$, and $w$ equals each nonzero vector with probability $1/12$. The exits are
\begin{equation}
e_k=c,\qquad
e_j=\begin{cases}c+r\,s_{jk}&\text{if $k$ is active}\\c+w+t\,s_{ij}&\text{if not,}\end{cases}\qquad
e_i=\begin{cases}c+w&\text{if $j$ is active}\\c+u\,s_{ik}&\text{if not.}\end{cases}
\end{equation}
Each boson inspects at most one other source, so the order is at most one by Lemma~\ref{lem:inspect}(a). With one active source the exit is uniform. With two active sources the exits differ by $r\,s_{jk}$, $t\,s_{ij}$ or $u\,s_{ik}$, and one of them is uniform, as required. With three active sources the exits are $c$, $c+r\,s_{jk}$ and $c+w$. They are all equal with probability $\frac12\cdot\frac34=\frac38$. Exactly two are equal with probability $\frac12\cdot\frac14+\frac12\cdot\frac12=\frac38$, and all are different with probability $\frac14$. These are the quantum values. The quantum law is uniform within each of the three types of patterns. So is the law of the model: $c$ is uniform, and the average over the ordering treats the three nonzero differences alike.
\end{proof}

For all fifteen contexts of four bosons in the balanced four-port, order one suffices as well; an exact certificate is among the ancillary files. Order one fails for $13$ bosons in sixteen modes. The smallest number of bosons for which it fails in a Sylvester interferometer is not known.

\section{What the order means}\label{sec:meaning}

\subsection{Relation to contextuality}\label{sec:contextuality}

For one quantum the order grades noncontextuality in the sense of Ref.~\cite{Spekkens2005}, and the premise of a definite channel can be replaced by a measurement. Let the experiment have one source state and, as alternatives behind the switches, the detectors and a which-channel measurement with outcomes $1,\dots,n$, which quantum theory predicts to be $k$ with probability $\pi_k$ if channel $k$ is open and zero if not. An ontological model assigns to each set $S$ of open channels a distribution $\mu_S$ of hidden states behind the switches, with total mass $\pi(S)$, and to each measurement a response function. A random blocking schedule draws $S$ from a probability distribution $\sigma$ and does not record it. The model represents it by $\sum_S\sigma(S)\mu_S$.

\begin{proposition}\label{prop:context}
Rates $\zeta^b_k\ge0$ of order at most $m$ that satisfy the sum rule in \eqref{eq:rates} for every detector $b$, and $\sum_b\zeta^b_k=\pi_k$, exist if and only if the experiment has an ontological model with $\sum_{R\subseteq T}(-1)^{\abs R}\mu_R=0$ for all sets $T$ of at least $m+2$ channels. For $m=1$ this condition holds if and only if the model represents alike any two blocking schedules that implement the same quantum operation.
\end{proposition}

\begin{proof}
The condition says that $S\mapsto\mu_S$ has order at most $m+1$. Let $\xi_b$ and $\tilde\xi_k$ be the response functions of the two measurements and put $\zeta^b_k(S\setminus\{k\})=\int\xi_b\tilde\xi_k\,d\mu_S$ for $k\in S$. Since $\int\tilde\xi_k\,d\mu_S$ is $\pi_k$ for $k\in S$ and zero otherwise, and since both sets of response functions sum to one, these rates have the required sums. As a function of all switches, $\int\xi_b\tilde\xi_k\,d\mu_S$ has order at most $m+1$ and vanishes for $x_k=0$, so it is $x_k$ times a polynomial of degree at most $m$ in the other variables. Conversely, given the rates, let the hidden states behind the switches be the pairs $(k,b)$, with the weight $\zeta^b_k(S\setminus\{k\})$ if $k\in S$ and zero otherwise. These weights have order at most $m+1$, and the two measurements read $k$ and $b$.

Let $m=1$. The operation for the set $S$ of open channels multiplies the element $(j,k)$ of the density matrix by $x_jx_k$. If $\mu_S$ has order at most two, it is a combination of the functions $x_jx_k$, because it vanishes for $S=\emptyset$. So $\sum_S\sigma(S)\mu_S$ depends only on the moments $\sum_S\sigma(S)x_jx_k$, that is on the quantum operation of the schedule. Conversely, for $\abs T\ge3$ let one schedule draw a set uniformly from the subsets of $T$ of even size and another from those of odd size. All moments $\sum_S\sigma(S)x_jx_k$ agree, so both implement the same operation, and if the model represents them alike, the condition holds for $T$.
\end{proof}

For $m=1$ the model is transformation noncontextual for blocking schedules. Theorem~\ref{thm:flow}(b) is thus a necessary and sufficient criterion for this form of noncontextuality, and the data are contextual for blocking if and only if their order exceeds one. The criterion assumes exact equivalences and one source state. If there are further source states, or if noncontextuality is demanded of preparations and measurements as well, it remains necessary but need not be sufficient. The bounds on the order of one quantum use only the rates, so they hold with either premise. Theorem~\ref{thm:one}(a) refers to a procedure. For $m=1$ it holds with either premise by Lemma~\ref{lem:inspect}(b), and for $m\ge2$ it needs premise (P1).

For several quanta, order zero is the analogue of a noncontextual assignment of values \cite{KochenSpecker1967}. The exit of each quantum is the value, the set of active sources is the context, and the question is whether one joint distribution of all exits reproduces the data of every context \cite{Fine1982,AbramskyBrandenburger2011}. The difference from the usual setting is that the values are never observed, since identical quanta carry no labels, and only the counts are compared.

\paragraph{What the order adds.} For one quantum the order is a grading of transformation contextuality, not an independent kind of nonclassicality. An order above one never occurs without contextuality for blocking. What the order adds is a number, whereas contextuality is a property that data have or do not have. The three channels with the amplitudes $1,-1,1$ and the five channels of Table~\ref{tab:small} are both contextual for blocking; the first data have order two, the second at least order three. A model of order $m\ge2$ has to represent alike only those schedules that agree in all moments up to order $m+1$. It may be contextual, so that its exclusion, as in Theorems~\ref{thm:one}(b) and~\ref{thm:balanced}, says more than a proof of contextuality does. The bounds on the number of inspections rest on premise (P1) and use no operational equivalence.

\paragraph{Order and quantum theory.} The descriptions of Definition~\ref{def:hidden} are all classical in the sense that they use ordinary probabilities for hidden states. The order ranks these descriptions and, through them, the data. It does not separate quantum theory from other theories. Quantum data occur at arbitrarily high order, and data of low order need not be quantum. For example, let three channels and a weak detector have the rates $P_{\{k\}}=1$, $P_{\{1,2\}}=P_{\{1,3\}}=4$, $P_{\{2,3\}}=0$ and $P_{\{1,2,3\}}=5$, in units of the rate of one channel. These numbers obey the pairwise law, and by \eqref{eq:three} their order is one. No quantum state gives them, because channels~2 and~3 would both have to be in phase with channel~1 and out of phase with each other. Three channels with a joint interference term, which quantum theory does not allow for one particle, have order two. What the theorems show for quantum data is a mismatch: the observed order never exceeds two, and the hidden order has no bound.

\subsection{Signed weights}\label{sec:signed}

If the weights of a description may be negative, the lowest order suffices. For one quantum the signed rates
\begin{equation}
\zeta_k(S)=\re\Bigl[\bar A_k\Bigl(A_k+\sum_{j\in S}A_j\Bigr)\Bigr]=q_k+\frac12\sum_{j\in S}I_{jk}
\end{equation}
have order one and satisfy the sum rule. They are the linear probabilities of Goldstein and Page \cite{GoldsteinPage1995} for the history ``channel $k$, then detection''. Divided by the detection probability they are the real parts of the weak values of the projectors on the channels, and weak values outside $[0,1]$ are known to be proofs of contextuality \cite{Pusey2014}. For several quanta let
\begin{equation}
Q_A(e)=\re\Bigl[\prod_{a\in A}\bar U_{e(a)a}\ \per_\pm\bigl(U_{e(a)a'}\bigr)_{a,a'\in A}\Bigr]
\label{eq:signed}
\end{equation}
be the weight of the assignment $a\mapsto e(a)$ of exits to the quanta in the context $A$.

\begin{proposition}\label{prop:signed}
The weights $Q_A$ add up to one and reproduce the count law \eqref{eq:many} for bosons and for fermions. Summing $Q_A$ over the exits of the quanta outside $J\subset A$ gives $Q_J$, so the weights of every group of quanta do not depend on which others are present.
\end{proposition}

\begin{proof}
For the last statement it is enough to sum over the exit of one quantum $a_0$. In the expansion $\per_\pm(U_{e(a)a'})=\sum_\sigma(\pm1)^\sigma\prod_aU_{e(a)\sigma(a)}$ the sum over $e(a_0)$ gives $\sum_b\bar U_{ba_0}U_{b\sigma(a_0)}=\delta_{\sigma(a_0),a_0}$. The permutations that fix $a_0$ remain, with unchanged signs, and give $Q_{A\setminus\{a_0\}}$. Repeating this gives the normalisation. For a pattern $B=\{b_1,\dots,b_{\abs A}\}$ the assignments $e$ with this pattern are its distinct reorderings. A reordering changes $\per_\pm(U_{e(a)a'})$ at most by a sign that it shares with the corresponding term of $\per_\pm U_{B,A}$. The sum of the products $\prod_a\bar U_{e(a)a}$ with these signs is $\overline{\per_\pm U_{B,A}}/\prod_bn_b(B)!$, so the weights of the pattern add up to \eqref{eq:many}.
\end{proof}

The lower bounds on the order are therefore consequences of positivity alone.

\subsection{Locality excludes every order}\label{sec:locality}

A premise of a different kind is needed to exclude descriptions of unrestricted order. Let the switches be operated at two distant stations and let the exits at one station be independent of the positions of the switches at the other. A description is then a local hidden-variable model whose settings are the positions of the switches, and it obeys the inequality of Clauser, Horne, Shimony and Holt (CHSH) \cite{CHSH1969}, whatever its order.

For one quantum per station the violation can be maximal. Let each station have two channels and two settings: both channels open, followed by a balanced beam splitter with detectors, or one channel closed by an absorber that registers the quantum. The first setting measures a superposition basis of the path qubit, and the second one measures the path. These are complementary measurements, and for a suitable maximally entangled state the CHSH value is $2\sqrt2$. Bell tests are known in which a setting decides whether a path is observed directly or interferes \cite{Hardy1994}, or whether a local process is switched on \cite{Cieslinski2026}.

For several quanta it is enough to change the occupation of in-channels of a passive interferometer with single quanta as inputs. In Appendix~\ref{app:bell} two signal bosons reach two stations through balanced beam splitters, and the setting at each station decides only whether two spare in-channels receive one boson each. All runs are kept, and the CHSH value is $2.0156$, an exact rational number above~$2$. The value is small, and larger ones may exist; without the restriction on the settings, violations close to $2\sqrt2$ are possible in postselection-free linear optics \cite{BrodGalvao2026}. In such an experiment no description of any order exists if the influence of the switches is local.

\section{Applications to scattering}\label{sec:scattering}

In this section the context is an arrangement of scatterers: which scattering centres are present, where they are, or how strongly a medium acts on the particle. None of the elements that set the context is a detector.

\subsection{Arrays of scattering centres}\label{sec:array}

A beam falls on $n$ scattering centres at the positions $\mathbf R_k$. In single scattering the amplitude at the momentum transfer $\mathbf Q$ is, up to a common factor,
\begin{equation}
A(S)=\sum_{k\in S}s_k\,e^{i\mathbf Q\cdot\mathbf R_k},
\label{eq:array}
\end{equation}
where $S$ is the set of centres present and $s_k$ is the scattering amplitude of centre~$k$. Channel~$k$ stands for scattering by centre~$k$. If this centre is removed, its channel is closed and the other amplitudes stay the same; the particles that it would have scattered remain in the beam and miss the detector. A detector at one angle covers a small solid angle, so that $q_k\ll\pi_k$, and only the first inequality in \eqref{eq:flow} matters. That every detected particle was scattered by one of the centres is premise (P1). As in Sec.~\ref{sec:contextuality} it can be replaced by a second measurement, here one that images the array.

\begin{figure}[t]
\centering
\includegraphics[width=\textwidth]{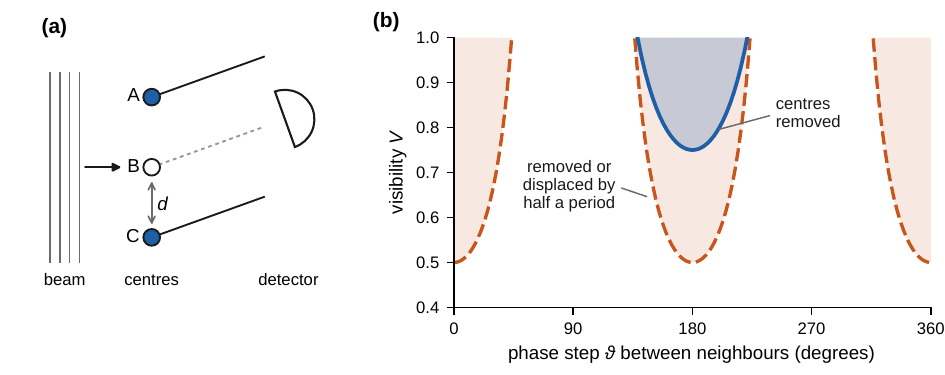}
\caption{Three identical scattering centres on a line. (a) Each centre can be removed; here $B$ is absent. The phase step $\vartheta$ between neighbours depends on their distance $d$ and on the scattering angle. (b) Above the solid curve, \eqref{eq:window}, there is no description of order one. If the centres can also be displaced by half a period, there is no model of copy number one above the dashed curve, \eqref{eq:three-sign}. Both curves are for a detector that covers a small solid angle.}
\label{fig:centres}
\end{figure}

\paragraph{Three centres.} Let three identical centres $A$, $B$, $C$ stand on a line with equal distances, and let $\vartheta$ be the phase step between neighbours and $V$ the visibility (Fig.~\ref{fig:centres}a). In units of the rate of a single centre, $P_{AB}=P_{BC}=2(1+V\cos\vartheta)$ and $P_{AC}=2(1+V\cos2\vartheta)$. Inequality \eqref{eq:three} with $B$ in the middle reads $3+4V\cos\vartheta\ge0$. With $A$ or $C$ in the middle it always holds, because $P_{AB}+P_{AC}-P_A=3-2V+2V\cos\vartheta+4V\cos^2\vartheta\ge3-\frac94V$. Order one therefore fails if and only if
\begin{equation}
V\cos\vartheta<-\tfrac34 ,
\label{eq:window}
\end{equation}
at full visibility in the range $139^\circ<\vartheta<221^\circ$ (Fig.~\ref{fig:centres}b).

For $\vartheta=\pi$ and $V=1$ this is the example of the introduction. Table~\ref{tab:centres} gives a description of order two, which is no restriction for three channels. The particles of $A$ are stopped if $B$ is added, and their rate doubles if $C$ is added. If both are present, they arrive at half the rate of a single centre, so that $C$ partly lifts the block imposed by~$B$. In every description the joint term of $B$ is at least~$1$, because its rate with all three centres is not negative. The three joint terms add up to zero, because the observed law is pairwise. Terms as large as the rate of a single centre thus cancel in the statistics. In the sense of Sec.~\ref{sec:contextuality}, order one requires that a model represent alike two random choices of the arrangement that no measurement on the particles can tell apart, if the choice is not recorded: one of $A$, $B$, $C$, $ABC$ with probability $1/4$ each, and one of $AB$, $AC$, $BC$ and no centre with probability $1/4$ each.

\begin{table}[t]
\centering
\caption{Three scattering centres at $\vartheta=\pi$ and $V=1$, with the amplitudes $+1,-1,+1$: rates in a description of order two, in units of the rate of a single centre. Separate influences are what order one requires with all three centres present. The joint term is the coefficient $c(T)$ in \eqref{eq:moebius} for the set $T$ of the two other centres.}
\label{tab:centres}
\small
\begin{tabular}{@{}lccccc@{}}
\toprule
& alone & in pairs & all three & separate influences & joint term\\
\midrule
Scattered by $A$ & $1$ & $0$ ($AB$), $2$ ($AC$) & $1/2$ & $1$ & $-1/2$\\
Scattered by $B$ & $1$ & $0$ ($AB$), $0$ ($BC$) & $0$ & $-1$ & $1$\\
Scattered by $C$ & $1$ & $0$ ($BC$), $2$ ($AC$) & $1/2$ & $1$ & $-1/2$\\
\midrule
Rate at the detector & & $0$ ($AB$), $0$ ($BC$), $4$ ($AC$) & $1$ & $1$ & $0$\\
\bottomrule
\end{tabular}
\end{table}

Influences that multiply instead of adding up fail as well. Suppose that, for fixed $\lambda$, each other centre changes the rate of a particle by a factor of its own. The dark pairs then require that $A$ and $B$ stop each other's particles and that $B$ and $C$ do so, and with all three centres no particle would arrive. The observed rate is~$1$.

\paragraph{Longer rows.} A row of $2p$ identical, equally spaced centres at $\vartheta=\pi$ has the amplitudes of Theorem~\ref{thm:balanced}. Order one fails for $V>1/p$, by \eqref{eq:flow} with all centres in $\Omega$. Eight centres exclude order two for $V>5/6$ and fourteen exclude order three for $V>15/16$ (Table~\ref{tab:small}), and the required order grows as the square root of the length of the row. If $\vartheta$ is a multiple of $2\pi$ and one centre is displaced by half a period, every pair that contains this centre is dark. By Theorem~\ref{thm:one}(a) no rule with fewer than $n-1$ inspections reproduces this: the particles that the displaced centre scatters have to take account of all other centres, however small the solid angle of the detector is.

\subsection{Arrangements that shift phases}\label{sec:phases}

A centre can be displaced instead of removed, and a medium shifts the phase of a wave without closing its channel. Let the arrangement $c$ multiply the amplitude of channel $k$ by a factor $t_k(c)$ that is zero or of modulus one. The state behind the arrangement has the matrix elements $t_j\bar t_k\,\psi_j\bar\psi_k$, so all statistics depend on $c$ only through the products $t_j\bar t_k$. The order of a response is defined through the set of open channels. The following grading also covers arrangements that close none. Let $\mathcal V_M$ be the span of all functions $c\mapsto\prod_{i=1}^Mt_{j_i}(c)\,\bar t_{k_i}(c)$. These functions determine what $M$ quanta that share the arrangement can reveal about it; their averages also define unitary designs \cite{Gross2007}. We say that an ontological model has \emph{copy number} $M$ if its distributions $\mu_c$ behind the arrangement depend on $c$ through functions in $\mathcal V_M$, that is $\mu_c=\sum_ig_i(c)\tau_i$ with $g_i\in\mathcal V_M$ and signed measures $\tau_i$. As in the proof of Proposition~\ref{prop:context}, copy number one is noncontextuality for unrecorded random arrangements. For blocking, $\mathcal V_M$ consists of the polynomials of degree at most $2M$ in the $x_k$ without constant term, so that copy number $M$ is order $2M-1$. If no channel is closed, the copy number never has to exceed the number of final measurements, because their outcomes can be drawn independently of each other. The proofs of the next two propositions are in Appendix~\ref{app:phase}.

\begin{proposition}[Sign flips]\label{prop:sign}
Let every channel be closed, open, or open with a phase shift of $\pi$, and let the final measurements be one detector and the which-channel measurement. A model of copy number one exists if and only if, for every set $\Omega$ of channels,
\begin{equation}
\sum_{\{j,k\}\subseteq\Omega}\abs{I_{jk}}\le\sum_{k\in\Omega}\min(q_k,\pi_k-q_k).
\label{eq:sign}
\end{equation}
\end{proposition}

For the three centres of Sec.~\ref{sec:array}, which can now also be displaced by half a period, the condition is
\begin{equation}
V\bigl(2\abs{\cos\vartheta}+\abs{\cos2\vartheta}\bigr)\le\tfrac32 .
\label{eq:three-sign}
\end{equation}
It fails near $\vartheta=\pi$ and also near $\vartheta=0$ (Fig.~\ref{fig:centres}b), so that three centres that scatter in phase suffice if $V>1/2$. For a uniform beam of $n$ paths, $\pi_k=1/n$, and a detector with real amplitudes of modulus $1/\sqrt n$, \eqref{eq:sign} reads $V\le1/(n-1)$. For two channels, a balanced beam and the detector amplitudes $(\cos a,\sin a)$ with $0<a\le\pi/4$ it reads $V\le\tan a$. This is the noncontextual bound on state discrimination of Ref.~\cite{SchmidSpekkens2018}, applied to channel~1 alone and the beam with one sign flipped. Two channels therefore suffice for contextuality unless the final beam splitter is balanced. Higher copy numbers fail as well if there are enough channels. For blocking, copy number two is order three, which nine channels exclude (Table~\ref{tab:small}), and by Theorem~\ref{thm:balanced} no copy number suffices for all numbers of channels.

\begin{proposition}[Phases]\label{prop:phase}
Let a quantum in the state $(\ket1+\ket2)/\sqrt2$ acquire one of the $2N$ relative phases $\theta_j=j\pi/N$, $N\ge2$, and let the final measurement be one of the $N$ bases $\{\ket{\theta_k},\ket{\theta_{k+N}}\}$, where $\ket\theta=(e^{i\theta}\ket1+\ket2)/\sqrt2$.
\begin{enumerate}[label=(\alph*)]
\item The smallest copy number of a model is $\lceil N/2\rceil$. If all phases and all such bases are admitted, no model of finite copy number exists.
\item With visibility $v$, that is if the outcome $\ket{\theta_k}$ has probability $\frac12[1+v\cos(\theta_j-\theta_k)]$, a model of copy number one exists if and only if $v\le v_1(N)$, where
\begin{equation}
v_1(N)=\frac2{N\sin(\pi/N)}\quad(N\text{ even}),\qquad v_1(N)=\frac1{N\sin(\pi/2N)}\quad(N\text{ odd}).
\label{eq:v1}
\end{equation}
\end{enumerate}
\end{proposition}

The statistics contain only the first harmonic of the phase. A hidden description needs harmonics up to the order $\lceil N/2\rceil$. For $N=3$ and copy number one, part~(a) is the proof of transformation contextuality with six rotations of a qubit about one axis in Sec.~VI of Ref.~\cite{Spekkens2005}, credited there to T.~Rudolph. Ten phases are needed to exclude copy number two. The threshold in (b) is $2/3$ for $N=3$, the visibility at which the inequality of Ref.~\cite{Mazurek2016} for six preparations and three measurements is saturated, and it tends to $2/\pi$ for large~$N$. For $N=2$ it is $1$, so that four phases show no contextuality with one source state. With the eigenstates of the three Pauli operators as sources and these operators as final measurements, the same four phases are contextual \cite{Schmid2026}, and the exact threshold of the visibility is $1/2$ \cite{Ghalichi2026}. Further source states can thus lower the thresholds of this section.

The copy number covers blocking, sign flips and phases, but the obstruction is not the same. For blocking it comes from arrangements in which the detector stays dark, together with the which-channel measurement. For phases it comes from pairs of states that can be distinguished with certainty. In both cases positivity forces zeros that functions of low degree cannot have.

\subsection{The effective coupling of a medium}\label{sec:medium}

The relative phase can be set by the effective coupling of a medium, or by the position of the source. Let two scalar probe fields $\Phi_1,\Phi_2$ with masses $m_1<m_2$ and coupling constants $\pm\kappa_\chi$ exchange a scalar of mass $m_\chi$ with heavy targets of density $\varrho$ and Yukawa coupling $y_\chi$. The two flavours are the channels. To first order the targets produce the static field $\chi=-y_\chi\varrho/m_\chi^2$, and at fixed energy flavour $a$ with momentum $k_a$ obeys $(\nabla^2+k_a^2\mp\kappa_\chi\chi)\Phi_a=0$. A slab of thickness $L$ then adds the phases $\pm\kappa_\chi y_\chi\varrho L/(2m_\chi^2k_a)$. Together with free flight over a distance $\ell$ the relative phase of the two flavours is
\begin{equation}
\theta=\frac{m_2^2-m_1^2}{k_1+k_2}\,\ell+\gamma,\qquad\gamma=\frac{\kappa_\chi y_\chi\varrho L}{2m_\chi^2}\Bigl(\frac1{k_1}+\frac1{k_2}\Bigr).
\label{eq:medium}
\end{equation}
The effective coupling $\gamma$ is set by the column density $\varrho L$, or by the target species, which can change its sign. A displacement of the source changes~$\ell$. The structure is that of neutrino oscillations in matter \cite{Wolfenstein1978}.

Equation~\eqref{eq:medium} assumes that the medium changes $k_a$ only slightly, so that reflection is negligible. Forward scattering on heavy targets leaves no record in them. With the scattering length $b=\kappa_\chi y_\chi/(4\pi m_\chi^2)$ of a single target, the phase of flavour $a$ has the modulus $2\pi\varrho\abs bL/k_a$, and scattering out of the beam reduces the intensity by a factor $e^{-\varrho\sigma L}$ with $\sigma\le4\pi b^2$. The exponent is at most $2k_a\abs b$ times the phase. For $k_a\abs b\ll1$ the medium is a phase switch with two channels, and neither channel is closed.

Two unrecorded random choices of the coupling act alike on the probe if they have the same mean value of $e^{i\theta}$. For example, $\theta=0,\pi$ with probability $1/2$ each and $\theta=0,2\pi/3,4\pi/3$ with probability $1/3$ each both remove the coherence between the flavours completely. Copy number one requires that a model represent such choices alike.

Let the two flavours have equal amplitudes, let $\theta$ take $2N$ equally spaced values over a period, by the choice of $\gamma$ or of $\ell$, and let the final measurements be the corresponding $N$ bases. By Proposition~\ref{prop:phase} the smallest copy number is $\lceil N/2\rceil$, and no finite copy number suffices if the coupling is varied continuously over a period. Six values of the coupling exclude copy number one if the visibility exceeds $2/3$. If flavour filters are added, two values are enough: the couplings with $\theta=0$ and $\theta=\pi$ and the two filters are the arrangements of Proposition~\ref{prop:sign}, and a detector that couples to $\cos a\,\Phi_1+\sin a\,\Phi_2$ with $0<a<\pi/4$ excludes copy number one for $V>\tan a$.

The dependence on the context does not arise when the microscopic parameters are combined into the effective coupling. Slabs that differ in $\varrho$, $L$ or $y_\chi$ and give the same $\theta$ act alike on the probe, and a model can represent them alike, for example with the wave function as the hidden state. The conflict arises if the coupling is chosen at random and the choice is not recorded. The hidden state then has to keep a finer record of the coupling than the quantum operation does: after the coherence between the flavours has been removed, it still depends on how this was done. It need not depend on values of the coupling that were not chosen.

The phase $2\pi\varrho bL/k$ is also the phase that a plate of thickness $L$ imposes on a beam in a neutron interferometer \cite{Klepp2014}. The results therefore hold for two paths and a plate of adjustable thickness as well.

\section{Tests}\label{sec:tests}

\paragraph{One particle.} Inequality \eqref{eq:one-inspect} with $n=3$ and $m=1$, $P_1\le P_{12}+P_{13}$, excludes order one if the visibility exceeds $3/4$. It needs three of the runs of a three-slit test of Sorkin's rule \cite{Sinha2010}, with the phase of one path shifted by $\pi$. A reconfigurable three-path interferometer on a chip has been used for such tests with single photons \cite{Hlousek2026}. The remaining runs test the premise that closing one path leaves the others unchanged. By \eqref{eq:visibility}, eleven paths exclude every rule with at most four inspections at $V>0.7$.

\paragraph{Scattering centres.} Three removable centres have been realised with trapped ions. In a crystal of three ions, single ions were switched to a spin state that scatters almost no light, and interference patterns were recorded for all eight arrangements \cite{Verde2025}. The distances between the ions, and with them $\vartheta$, can be adjusted, and the ions can be imaged individually \cite{Wolf2016}. By \eqref{eq:window} a test of order one needs a visibility above $3/4$ near $\vartheta=\pi$. The fringe visibilities reported in Ref.~\cite{Wolf2016}, $45\%$ for two and $23\%$ for three ions, are too low. Multiple scattering has to be excluded by a test of the pairwise law, $P_{ABC}=P_{AB}+P_{BC}+P_{AC}-P_A-P_B-P_C$, in the same data.

\begin{figure}[t]
\centering
\includegraphics[width=0.62\textwidth]{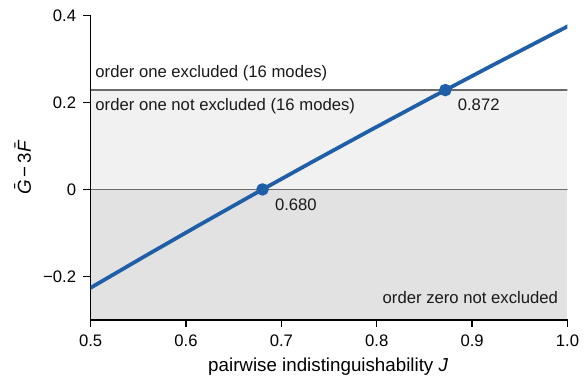}
\caption{Test with three photons at a time. The combination $\Gbar-3\Fbar$ for photons with equal real overlaps, as a function of the pairwise indistinguishability $J$. Descriptions of order zero require $\Gbar-3\Fbar\le0$, and descriptions of order one in the 16-mode Sylvester interferometer with all in-channels used require $\Gbar-3\Fbar\le8/35$.}
\label{fig:photons}
\end{figure}

\paragraph{Three photons.} Single photons are not perfectly indistinguishable. If the internal states of the photons from $x$ and $y$ have the overlap $g_{xy}=\langle\phi_x|\phi_y\rangle$, the probabilities in Theorem~\ref{thm:bosons} are
\begin{equation}
F_{xy}=\frac{1-\abs{g_{xy}}^2}2,\qquad
G_{\{x,y,z\}}=\frac{9+\abs{g_{xy}}^2+\abs{g_{yz}}^2+\abs{g_{zx}}^2-6\re(g_{xy}g_{yz}g_{zx})}{16}
\label{eq:overlap}
\end{equation}
(Appendix~\ref{app:overlap}). For equal real overlaps let $J=\abs g^2$ be the pairwise indistinguishability, which is the visibility of two-photon interference at a balanced beam splitter. The inequality $\Gbar\le3\Fbar$ for order zero is violated if $J>0.6803$, for three photons in the balanced four-port. Order one is excluded in the $16$-mode interferometer with all in-channels used if $\Gbar-3\Fbar>8/35$, that is $J>0.872$ (Fig.~\ref{fig:photons}). The constant $8/35$ cannot be lowered, since the bound is attained at $\Fbar=0$. Three-photon interference in small interferometers has been observed \cite{Menssen2017,Agne2017}. Programmable interferometers with $20$ modes and $98\%$ two-photon visibility \cite{Taballione2023}, and time-bin interferometers with up to eight photons in $16$ modes \cite{Carosini2024}, have been reported. The test of order one requires all $120$ pairs and $560$ triples of the $16$ in-channels, or a random sample of them. Two photons can leave through the same out-channel, so the detectors have to resolve photon numbers. For order zero and for Theorem~\ref{thm:bosons}(b), lost photons can be counted as an additional exit (Appendix~\ref{app:overlap}). In $32$ modes order one is then excluded without the assumption of fair sampling if indistinguishable photons are detected with a probability above $0.803$ each. For $16$ modes the argument requires that the detected runs are a fair sample.

\paragraph{Pairs with fermionic exits.} Theorem~\ref{thm:fermions} needs runs with two quanta only. Photon pairs in an antisymmetric internal state obey the fermionic rule in any linear interferometer \cite{Matthews2013}. With all sixteen in-channels of the $16$-mode interferometer, a mean fraction of forbidden pairs below $7/120\approx5.8\%$ excludes order zero. Such pairs are entangled in the internal degree of freedom and are not emitted by independent sources. The descriptions in Theorem~\ref{thm:fermions} allow arbitrary correlations through $\lambda$, but $\lambda$ must not depend on the context. The two in-channels, for all $120$ choices, therefore have to be selected independently of the emission, for example by switches behind the pair source.

\section{Relation to earlier work}\label{sec:prior}

\paragraph{Order of interference.} Sorkin's hierarchy \cite{Sorkin1994} classifies theories by the order of the interference terms in the statistics. Many-particle versions have been derived and tested \cite{Pleinert2020,Pleinert2021}. The absence of third-order terms has served as a postulate in a reconstruction of quantum theory \cite{Barnum2014}, and it bounds contextuality in general theories \cite{Henson2015}. Horvat and Daki\'c \cite{HorvatDakic2021} relate the order of interference to parity games and show that it is additive under the composition of systems. Horvat \cite{Horvat2026} proposes a principle that bounds the number of mediating events into which the joint influence of $m$ events on another event can be separated. Probabilistic models with interference of every finite order have been constructed \cite{Alencar2026}. In these works the order is a property of the statistics or of the operational theory. Here the statistics are those of quantum theory, with low order throughout, and the order is that of a hidden description.

\paragraph{Unbounded hidden resources.} The results of Coiteux-Roy, Wolfe and Renou have a similar form \cite{CoiteuxRoy2021a,CoiteuxRoy2021b}: no causal theory in which nonlocal resources connect at most $k$ parties, supplemented by shared randomness, reproduces all quantum correlations, for any $k$. They extend Svetlichny's distinction between three-body and two-body nonseparability \cite{Svetlichny1987}. Their scenario has space-like separated parties and networks of sources. The present results concern one device, no choice of measurement and no locality, and the bounded quantity is the number of channels in the response of one particle. In certain tasks one qubit replaces an arbitrarily large number of classical bits~\cite{GalvaoHardy2003}.

\paragraph{Gradings of contextuality.} Each level of the present grading is a statement of a known kind. Noncontextuality can be demanded relative to any chosen set of operational equivalences \cite{Schmid2018,Schmid2026}, and a smaller set gives a weaker demand. Orders and copy numbers select a nested family of such sets. New, as far as we know, are this family, the integer that it assigns to a set of data, and the bounds on this integer. The closest grading that we found is very recent. \AA sljung and Grabarczyk \cite{Asljung2026} classify local hidden-variable models for the decays of two particles by the highest spherical harmonic in the response functions. For spin $J$ the noncontextual models do not go beyond harmonic $2J$, and the exact zeros of a singlet correlation exclude every finite level. There the level refers to the direction of a decay product, and locality is assumed. Here it refers to the arrangement, one device is enough, and we ask for the smallest level that reproduces given data.

Other measures are the contextual fraction \cite{Abramsky2017}, the least invasiveness of measurements that reproduces the data \cite{Navoni2026}, and the excess of the distance between the hidden distributions of preparations over the distinguishability of these preparations \cite{Marvian2020,ChaturvediSaha2020}. The rank of contextuality \cite{Horodecki2023} is an integer, the smallest number of noncontextual behaviours needed to simulate a contextual one, and the memory cost \cite{Kleinmann2011} counts the states of a classical device that simulates sequential measurements. A hierarchy that orders theories by how contextual they are is defined in Ref.~\cite{Catani2026}. Several copies of a system have been used to grade the incompatibility of measurements \cite{Carmeli2016}. For noncontextual models they can supply additional constraints \cite{Schmid2026}; here they define weaker ones.

\paragraph{Contextuality of interference.} The two-path phenomenology of interference has a noncontextual model \cite{Catani2023}; in the present terms two channels never need more than order one. With finer data, such as the trade-off between path distinguishability and visibility, or unbalanced beam splitters, two paths suffice for contextuality \cite{Catani2023b,Wagner2024}; compare the condition $V\le\tan a$ in Sec.~\ref{sec:phases}. A three-path interferometer in which five successive measurement bases serve as contexts violates a Kochen--Specker inequality \cite{Hofmann2023,Hance2026}, and every violation requires that the counts in one output rise when an inner path is blocked \cite{Sagawa2026}. The inequality used there bounds one probability by the sum of two others, as \eqref{eq:one-inspect} does for $n=3$ and $m=1$, but its terms belong to different measurement bases and not to different sets of open channels. With three channels, the data $P_{12}=P_{23}=0$, $P_2>0$ are a form of the three-box paradox with blocked paths, whose relation to contextuality and to disturbance by measurements has been analysed \cite{LeiferSpekkens2005,PuseyLeifer2015,Maroney2017,BlasiakBorsuk2022} and tested \cite{George2013}. Slit experiments have been described by which-slit variables that depend on the set of open slits \cite{DzhafarovKujala2018}, without a restriction on the form of this dependence. Transformations enter proofs of contextuality for rotations of a qubit \cite{Spekkens2005}, for the stabiliser operations on a qubit \cite{Lillystone2019} and for linear response \cite{Lostaglio2020}, and general methods for experiments with transformations have been developed \cite{Schmid2026,Yianni2026}; Theorem~\ref{thm:flow} is an explicit criterion for blocking, for arbitrary probabilities and any number of channels.

\paragraph{Contextuality of identical particles.} It has been discussed for bosonic bunching \cite{Kurzynski2014,TichyAndersen2014,Kurzynski2017}, with observables of the particles as the tested quantities, and the identity of particles has been analysed as a resource for nonlocality \cite{BlasiakMarkiewicz2025}. We did not find the assignment of exits with the set of occupied in-channels as context, nor a grading of the required influence, in the literature known to us.

\paragraph{Polynomials.} Degree bounds for bounded polynomials are standard in query complexity \cite{NisanSzegedy1994,Beals2001,BuhrmandeWolf2002}. Lemma~\ref{lem:endpoint} is a variant of such bounds with the dependence on the starting value that is needed here; we do not claim that it is new.

\section{Discussion}\label{sec:discussion}

The low order of the statistics does not carry over to the behaviour of particles with definite channels. Their responses must depend jointly on a number of other channels that grows with the size of the experiment, even if each run contains one, two or three particles. This dependence is not visible in the data, because the joint terms cancel in every observable quantity. For one particle this is \eqref{eq:cancel}, and Table~\ref{tab:centres} shows it for three centres.

The conclusion is conditional on the premises of Sec.~\ref{sec:premises}. The most substantial one is that particles have definite channels, or labels, at all. A reader who rejects it can take the results as a measure of what the picture costs.

\paragraph{Open problems.}
\begin{enumerate}[label=(\arabic*),beginpenalty=10000]
\item For one quantum and all $2^n$ configurations, the order is at most $n-1$, and Theorem~\ref{thm:balanced} gives examples in which it grows as $\sqrt n$. The instances of Table~\ref{tab:small} do better at small $m$. The largest order as a function of $n$ is not known.
\item Closed criteria for orders two and higher, and for more than two classes of amplitudes. For four channels, whether order two still suffices if all detectors are recorded.
\item The smallest number of bosons for which order one fails, and the growth of the order if contexts of all sizes are included. For fermions, the logarithmic gap between Theorem~\ref{thm:fermions}(b) and Proposition~\ref{prop:sqrt}.
\item Inequalities for order one that allow for losses with fewer modes than Theorem~\ref{thm:bosons}(b), and inequalities that hold with approximate operational equivalences in the sense of Sec.~\ref{sec:contextuality}.
\item The copy number for preparations and measurements. An unrecorded random choice of a preparation or a measurement can be graded in the same way, by the number of systems that share the choice. We have graded arrangements only.
\item Scattering with interactions between the quanta. Lemma~\ref{lem:observed} assumes a passive linear device. With interactions the observed order is not bounded by the number of quanta in the same way, and the comparison of the two orders has to be set up anew.
\end{enumerate}

\section*{Data and code availability}

The proofs do not depend on computation. The finite claims (Table~\ref{tab:small}, \eqref{eq:pstar}, the statement on four bosons, and Appendix~\ref{app:bell}) are verified in exact rational arithmetic by a Python script that uses only the standard library. It also checks the numerical examples in the text; the few that involve roots, and the models of Proposition~\ref{prop:phase}, are evaluated in floating point. The scan by which the left half of Table~\ref{tab:small} was found used floating-point linear programs and is not included. The script, its data file and the script for the figures are ancillary files of this preprint (Appendix~\ref{app:anc}).

\section*{Author contributions and use of AI}

T.H. posed the problem of a contextuality-like property for scattering and event-based experiments, proposed the effective coupling of a medium and the displacement of the source as arrangements that set the context (Sec.~\ref{sec:medium}), asked for the unification of two earlier manuscripts on which this paper is based, and directed the work. The definitions, statements, proofs, computations, the literature search, the figures and the text were produced with the AI assistant Claude (Anthropic; models Claude Fable~5.2, Claude Opus~5.5 and Claude Opus~5.6) in a dialogue with the author in December 2026. Within that dialogue the proofs were re-derived in a separate pass, the finite claims were checked in exact arithmetic, and every reference was compared with its registry or arXiv record. The author takes full responsibility for the content of the paper.

\appendix

\section{Proof of Proposition~\ref{prop:sqrt}}\label{app:sqrt}

\begin{lemma}\label{lem:partition}
For every $R\ge0$ there is a constant $C$ such that for every $N\ge1$ there are real polynomials $a_0,\dots,a_R$ of degree at most $C\sqrt N$ with $a_j(s)\ge0$ and $\sum_ja_j(s)=1$ for $s=0,1,\dots,N$, and $a_j(i)=\delta_{ij}$ for $0\le i,j\le R$.
\end{lemma}

\begin{proof}
For $R=0$ take $a_0=1$. Let $R\ge1$ and $\ell=R+1$. For an integer $k\geq1$ put
\begin{equation}
h_k(s)=\frac1k\,U_{k-1}\Bigl(1-\frac{2s}{\ell k^2}\Bigr)=\frac{\sin k\theta}{k\sin\theta},\qquad\cos\theta=1-\frac{2s}{\ell k^2},
\end{equation}
with $U_{k-1}$ the Chebyshev polynomial of the second kind. For fixed $s$ and $k\to\infty$ we have $k\theta\to z_s=2\sqrt{s/\ell}$ and $h_k(s)\to\sin z_s/z_s$. The function $\sin z/z$ decreases on $[0,\pi]$, and its modulus is below $0.22$ for $z\ge\pi$. Since $z_s<2$ for $s\le R$ and $z_s\ge2$ for $s\ge R+1$, the limits for $s\le R$ exceed $\sin2/2>0.45$, and those for $s\ge R+1$ are at most $\sin2/2$ in modulus. For $0<s\le\ell k^2/2$ the bound $\abs{U_{k-1}(\cos\theta)}\le1/\sin\theta$ and $\sin^2\theta=\frac{4s}{\ell k^2}\bigl(1-\frac s{\ell k^2}\bigr)\ge\frac{2s}{\ell k^2}$ give $\abs{h_k(s)}\le\sqrt{\ell/(2s)}$. This is small for large $s$, uniformly in $k$, and only finitely many $s$ remain. So there are $k_0$, $\omega<1$ and $C'$, depending only on $R$, such that for $k\ge k_0$, $j\le R$ and integers $R+1\le s\le\ell k^2/2$
\begin{equation}
\Bigl|\frac{h_k(s)}{h_k(j)}\Bigr|\le\min\Bigl(\omega,\frac{C'}{\sqrt s}\Bigr).
\end{equation}
For a positive integer $q$ put
\begin{equation}
a_j(s)=\prod_{i\le R,\,i\ne j}\Bigl(\frac{s-i}{j-i}\Bigr)^2\Bigl(\frac{h_k(s)}{h_k(j)}\Bigr)^{2q}\quad(j<R),\qquad a_R=1-\sum_{j<R}a_j .
\end{equation}
Then $a_j(i)=\delta_{ij}$ for $i,j\le R$, and $a_j\ge0$ for $j<R$. For integers $s\ge R+1$ we have $\sum_{j<R}a_j(s)\le R\,s^{2R}\min(\omega,C'/\sqrt s)^{2q}$, which is at most $1$ for all these $s$ if $q$ is chosen large enough, depending only on $R$. Hence $a_R\ge0$ for $s=0,\dots,N$ if $N\le\ell k^2/2$. The degree is at most $2R+2q(k-1)$. With $k=\max(k_0,\lceil\sqrt{2N/\ell}\,\rceil)$ it is at most $C\sqrt N$.
\end{proof}

\begin{proof}[Proof of Proposition~\ref{prop:sqrt}]
Start from a description of unrestricted order that reproduces the data; one is given in Sec.~\ref{sec:order}. For fixed $\lambda$ and one quantum let $D_T$ be its exit law if the set of other open channels or active sources is $T$. Only the laws with $\abs T\le R=r-1$ occur in the tested configurations. Let $a_0,\dots,a_R$ be the polynomials of Lemma~\ref{lem:partition}, with $N$ replaced by $n$ in the case of channels, and define
\begin{equation}
\tilde D(S)=\sum_{j=0}^R\frac{a_j(\abs S)}{\binom{\abs S}j}\sum_{T\subseteq S,\ \abs T=j}D_T .
\end{equation}
Terms with $j>\abs S$ are zero. Since $a_j$ vanishes at $0,\dots,j-1$, the quotient $a_j(s)/\binom sj$ is a polynomial of degree $\deg a_j-j$, and $\sum_{T\subseteq S,\abs T=j}D_T$ has order at most $j$. So $\tilde D$ has order at most $\max_j\deg a_j\le C\sqrt N$. For every $S$ it is a convex combination of the laws $D_T$, hence a probability distribution. For $\abs S\le R$ only the term $j=\abs S$, $T=S$ remains, and $\tilde D(S)=D_S$. Replacing the laws $D$ by $\tilde D$ for every quantum and every $\lambda$ gives the required description.
\end{proof}

\section{Proofs for Section~\ref{sec:weak}}\label{app:balanced}

\subsection*{Proposition~\ref{prop:four}}

Write $\rho_k(S)$ for the rate of channel $k$ if $S\ni k$ is the set of all open channels. Order two restricts only the rates with all four channels open. For $\abs S\le3$ the rates can be any nonnegative numbers with $\sum_{k\in S}\rho_k(S)=P_S$. With $c(T)=0$ for the set $T$ of the three other channels in \eqref{eq:moebius}, the rate of channel~$k$ with all channels open is then
\begin{equation}
\sum_{T\ni k}\rho_k(T)-\sum_{j\ne k}\rho_k(\{j,k\})+q_k=\sum_{T\ni k}\rho_k(T)+\sum_{j\ne k}\rho_j(\{j,k\})-d_k,\qquad d_k=\sum_{j\ne k}P_{\{j,k\}}-q_k,
\label{eq:four}
\end{equation}
where $T$ runs over the sets of three channels. The four rates add up to $P_{\{1,2,3,4\}}$ by \eqref{eq:pairwise}, and they have to be nonnegative. This is a transport problem. Every set $S$ of two or three channels distributes the weight $P_S$ over its members, where the part $\rho_j(\{j,k\})$ of a pair goes to~$k$, and channel~$k$ has to receive at least $d_k$. By the max-flow min-cut theorem it is solvable if, for every nonempty set $\Omega$ of channels, the sets that meet $\Omega$ have together at least the weight $\sum_{k\in\Omega}d_k$. This condition reads
\begin{equation}
\sum_{U\subseteq\Omega,\ \abs U=2}P_U-\sum_{k\in\Omega}q_k\ \le\sum_{T\cap\Omega\ne\emptyset}P_T .
\end{equation}
For one channel the left-hand side is not positive. For three channels it equals $P_\Omega$ by \eqref{eq:pairwise}, and $T=\Omega$ is one of the terms on the right. For four channels the right-hand side minus the left-hand side is $P_{\{1,2,3,4\}}$. For $\Omega=\{1,2\}$ the left-hand side is $I_{12}$, and all four sets $T$ occur on the right. Both sides are linear in the data, and data with reduced coherence are sums of coherent data, so that we may take $P_S=\abs{\sum_{k\in S}A_k}^2$. For given $A_1,A_2$ the right-hand side is smallest at $A_3=A_4=-\frac25(A_1+A_2)$, and
\begin{equation}
\sum_TP_T-I_{12}\ \ge\ \abs{A_1-A_2}^2+\tfrac25\abs{A_1+A_2}^2\ \ge\ 0 .
\end{equation}

\subsection*{Theorem~\ref{thm:balanced}(b), (c)}

Let $m\ge2$. If $\kappa$ satisfies \eqref{eq:kappa}, the polynomial $a(t)=(t+1)(1-t\kappa(t))$ has degree at most $m$ and
\begin{equation}
a(-1)=0,\qquad a(0)=1,\qquad0\le a(t)\le1\quad(t=1,\dots,p-1).
\label{eq:a}
\end{equation}
Conversely, a polynomial $a$ of degree at most $m$ with \eqref{eq:a} is divisible by $t+1$, and $\kappa(t)=\bigl[1-a(t)/(t+1)\bigr]/t$ is a polynomial of degree at most $m-2$ that satisfies \eqref{eq:kappa}.

\paragraph{(b)} For $m=1$, Theorem~\ref{thm:flow} with $\Omega$ the set of all channels excludes nonnegative rates if $2p^2>2p$, that is for $p\ge2$. Let $m\ge2$ and $p\ge2m^2+1$, and suppose that $a$ satisfies \eqref{eq:a}. Put $h=1-a$, so that $h(-1)=1$, $h(0)=0$ and $0\le h\le1$ at $1,\dots,p-1$. Take the $m+2$ nodes $-1$, $0$ and $t_j=2j^2$, $j=1,\dots,m$. They are integers not larger than $p-1$. The divided difference of order $m+1$ of $h$ vanishes:
\begin{equation}
w_{-1}+\sum_{j=1}^mw_j\,h(t_j)=0,\qquad w_i=\prod_{l\ne i}\frac1{t_i-t_l},
\end{equation}
where the products run over the nodes, $t_{-1}=-1$ and $t_0=0$. The signs of the $w_i$ alternate along the ordered nodes $-1,0,t_1,t_2,\dots$, so $w_j$ has the sign of $w_{-1}$ for odd $j$. Therefore
\begin{equation}
\abs{w_{-1}}\le\sum_{j\text{ even}}\abs{w_j} .
\label{eq:even}
\end{equation}
On the other hand, with $\Pi_m=\prod_{l=1}^m\bigl(1+\frac1{2l^2}\bigr)$ and $\prod_{l\ne j}\frac{l^2}{\abs{l^2-j^2}}=\frac{2\,(m!)^2}{(m-j)!\,(m+j)!}$,
\begin{equation}
\frac{\abs{w_j}}{\abs{w_{-1}}}=\frac{\prod_{l\ne j}(2l^2+1)}{2j^2\prod_{l\ne j}2\abs{l^2-j^2}}
=\frac{\Pi_m}{j^2+\frac12}\cdot\frac{(m!)^2}{(m-j)!\,(m+j)!}<\frac{\Pi_\infty}{j^2},
\end{equation}
where $\Pi_\infty=\sinh(\pi/\sqrt2)/(\pi/\sqrt2)<2.052$. Since $\sum_{j\text{ even}}j^{-2}=\pi^2/24$, the right-hand side of \eqref{eq:even} is less than $0.85\,\abs{w_{-1}}$, a contradiction.

\paragraph{(c)} Let $m=2k-1$ with $k\ge2$ and
\begin{equation}
a(t)=(t+1)\Bigl[\frac1k\,U_{k-1}\Bigl(1-\frac{2t}{k^2}\Bigr)\Bigr]^2 .
\end{equation}
This is a polynomial of degree $m$ with $a(-1)=0$, and $a(0)=1$ because $U_{k-1}(1)=k$. It is nonnegative for $t\ge-1$. With $\abs{U_{k-1}(y)}\le(1-y^2)^{-1/2}$ and $1-y^2=\frac{4t}{k^2}\bigl(1-\frac t{k^2}\bigr)$ for $y=1-2t/k^2$, we get for $1\le t\le k^2/2$
\begin{equation}
a(t)\le\frac{t+1}{4t\,(1-t/k^2)}\le\frac{t+1}{2t}\le1 .
\end{equation}
So \eqref{eq:a} holds if $p-1\le k^2/2$, and part (a) gives the rates.

\paragraph{Exact values.} By (a), order $m\ge2$ fails at $p$ if and only if no polynomial of degree at most $m$ satisfies \eqref{eq:a}. This is a linear program in one variable. For $p=p^*(m)$ in \eqref{eq:pstar} a set of $m+2$ nodes, as in the proof of (b), certifies that there is no such polynomial, and for $p=p^*(m)-1$ a polynomial with rational coefficients is given. The script checks both in exact arithmetic for $2\leq m\le20$.

\section{Proofs for Section~\ref{sec:phases}}\label{app:phase}

\subsection*{Proposition~\ref{prop:sign}}

As in Proposition~\ref{prop:context}, a model of copy number one exists if and only if there are rates $\zeta_k\in\mathcal V_1$ with $0\le\zeta_k\le\pi_k$ that vanish if channel $k$ is closed and add up to the detection probability. On these arrangements $\mathcal V_1$ is spanned by the indicators $x_l=t_l^2$ and the products $t_jt_l$. A function in $\mathcal V_1$ that vanishes whenever channel $k$ is closed contains only $x_k$ and the products $t_kt_j$, as one sees by evaluating it with one or two other channels open. The data with one and two open channels then give $\zeta_k=q_kx_k+\sum_j\beta_{kj}t_kt_j$ with $\beta_{jk}+\beta_{kj}=I_{jk}$. If all channels are open, the signs can be chosen such that all terms of the sum over $j$ are negative, or all positive. The bounds on $\zeta_k$ are therefore equivalent to $\sum_j\abs{\beta_{kj}}\le\min(q_k,\pi_k-q_k)$. Each pair has to distribute a weight of at least $\abs{I_{jk}}$ over its two channels, and the condition follows as in Theorem~\ref{thm:flow}(a).

\subsection*{Proposition~\ref{prop:phase}}

(a) On these arrangements $\mathcal V_M$ is spanned by the harmonics $e^{ih\theta}$ with $\abs h\le M$. The states for $\theta_j$ and $\theta_{j+N}$ are perfectly distinguishable by a measurement of the experiment, so $\mu_j$ and $\mu_{j+N}$ are mutually singular. Take densities with respect to a common measure. For almost every hidden state $\lambda$ with $\mu_j(\lambda)>0$ for some $j$, and for $M<N$, $e^{iM\theta_j}\mu_j(\lambda)$ is a nonzero polynomial of degree at most $2M$ in $e^{i\pi j/N}$. It vanishes for at least one of $j$, $j+N$ for every $j$, that is at $N$ or more points. Hence $M\ge N/2$. If all phases are admitted, this holds for every $N$.

For the converse let $\alpha_k=(k+\frac12)\pi/N$ and define a \emph{paired bit} $y=\pm1$ with probabilities $\frac12[1+y\cos(\theta-\alpha_k)/\cos\frac\pi{2N}]$. These are probabilities at the $2N$ phases, because $\theta_j-\alpha_k$ is an odd multiple of $\pi/2N$. The bit answers two neighbouring bases: $\ket{\theta_k}$ and $\ket{\theta_{k+1}}$ if $y=1$, and the opposite outcomes if $y=-1$. A \emph{single bit} with probabilities $\frac12[1+y\cos(\theta-\theta_k)]$ answers the basis $k$ alone. The hidden state consists of a random matching of the cycle of $N$ bases and independent bits for its parts. For even $N$ the matching is one of the two perfect matchings, with probability $\frac12$ each. For odd $N$ one basis, chosen at random, is left single and the others are matched. With $\delta=\theta-\theta_k$, the answer $\ket{\theta_k}$ has probability $\frac12[1+\cos\delta\pm\sin\delta\tan\frac\pi{2N}]$ if basis $k$ is paired with its right or left neighbour, and $\frac12(1+\cos\delta)$ if it is single. Both neighbours are equally likely, so the average is $\cos^2\frac\delta2$, as required. The distribution of the hidden state is a product of $\lceil N/2\rceil$ factors that contain first harmonics only.

(b) Let $n_j=(\cos\theta_j,\sin\theta_j)$. In a model of copy number one, the densities with respect to a common measure are $\mu_j(\lambda)=u(\lambda)+n_j\cdot w(\lambda)$ with a number $u$ and a vector $w\in\mathbb R^2$. Since $n_{j+N}=-n_j$, $\mu_j\ge0$ for all $j$ means $\abs{n_j\cdot w}\le u$ for all $j$, and $\int u=1$. Let $R_k(\lambda)\in[-1,1]$ be the difference of the response functions of the outcomes $\ket{\theta_k}$ and $\ket{\theta_{k+N}}$. The data give $\int R_k\,(u+n_j\cdot w)=v\,n_j\cdot n_k$ for all $j$, hence $\int R_k\,w=v\,n_k$. Therefore
\begin{equation}
Nv=\sum_{k=0}^{N-1}n_k\cdot\!\int R_k\,w\ \le\int\sum_{k=0}^{N-1}\abs{n_k\cdot w} .
\label{eq:v-bound}
\end{equation}
For given $u$ the integrand is a convex function of $w$ on the regular $2N$-gon $\abs{n_j\cdot w}\le u$. It is largest at the corners, where $w$ has the length $u/\cos\frac\pi{2N}$ and points to the middle between two neighbouring $n_j$. There it equals $u\,\Lambda_N/\cos\frac\pi{2N}$ with $\Lambda_N=\sum_{k=0}^{N-1}\abs{\cos((k+\frac12)\frac\pi N)}$, which is $1/\sin\frac\pi{2N}$ for even $N$ and $\cot\frac\pi{2N}$ for odd $N$. Hence $v\le\Lambda_N/(N\cos\frac\pi{2N})=v_1(N)$.

Conversely, let $\lambda$ be one of the $2N$ unit vectors $e$ in the middle between two neighbouring $n_j$, with the probabilities $\mu_j(e)=[1+n_j\cdot e/\cos\frac\pi{2N}]/2N\ge0$, and let $R_k(e)$ be the sign of $n_k\cdot e$, or zero if $n_k\cdot e=0$. By symmetry $\sum_eR_k(e)=0$, and $\sum_eR_k(e)\,e$ is parallel to $n_k$ and has the length $\sum_e\abs{n_k\cdot e}=2\Lambda_N$. So $\sum_eR_k(e)\mu_j(e)=v_1(N)\,n_j\cdot n_k$. For smaller $v$ multiply $R_k$ by $v/v_1(N)$.

\section{Partially distinguishable photons and losses}\label{app:overlap}

Let the photon from $x$ have the internal state $\phi_x$. For three photons the probability of an ordered triple of exits is a sum over pairs of permutations, and only their quotient $\sigma$ enters through the factor $\prod_i\langle\phi_i|\phi_{\sigma(i)}\rangle$ \cite{Tichy2015}. The probability $G$ is therefore a constant plus a multiple of $\sum\abs{g}^2$ plus a multiple of $\re(g_{xy}g_{yz}g_{zx})$; by the symmetry of the Sylvester matrix the three transpositions contribute alike. The constants follow from three cases. Distinguishable photons leave independently and uniformly over the four classes, so $G=9/16$. Three indistinguishable photons give $3/8$. For two indistinguishable photons and one distinguishable from them, $\abs{g_{xy}}=1$ and $g_{xz}=g_{yz}=0$, the first two satisfy their rule. They are in the same class with probability $\frac12$ and the third is then in another class with probability $\frac34$; if they are in different classes, the third joins one of them with probability $\frac12$. Hence $G=\frac38+\frac14=\frac58$. This gives \eqref{eq:overlap}. For two photons, $F$ is $\frac12$ for distinguishable and zero for indistinguishable ones and is linear in $\abs g^2$.

At order zero, losses can be included as an additional exit. Let $G_T$ be the probability that all three photons are detected and exactly two are in the same class, and let $F_{xy}$ be the probability that both photons are detected with a forbidden difference. A hidden state of order zero that contributes to $G_T$ assigns detected exits to all three quanta and violates one of the pair rules, so $\Gbar\le3\Fbar$ remains valid. If each photon is detected with probability $\eta$, the left-hand side acquires a factor $\eta^3$ and the right-hand side a factor $\eta^2$. The inequality is violated for $\eta>8(1-J)/(3+J-2J^{3/2})$, which is $0.191$ for $J=0.95$ and $0.040$ for $J=0.99$.

The same definitions can be used in Theorem~\ref{thm:bosons}(b). Its proof only counts how often an exit changes, so $\Gbar\le3\Fbar+6m/(N-1)$ holds with losses as well. For indistinguishable photons this excludes $m$ inspections if $\eta^3>16m/(N-1)$. With $m=1$ and $N=32$ order one is excluded if $\eta>0.803$. The proof of Theorem~\ref{thm:bosons}(c) does not extend in this way, because a photon that is lost in one context can violate the rules with every partner in another.

\section{A Bell test that changes only occupations}\label{app:bell}

Two signal bosons, $i=1,2$, enter two balanced beam splitters, which send each of them to station $A$ or to station $B$ with amplitudes $1/\sqrt2$. Each station has four in-channels, namely the arms of the two signals and two spare in-channels, a fixed orthogonal matrix, and four counting detectors. The setting $0$ leaves the spare in-channels empty and the setting $1$ sends one boson into each. Up to this choice everything is fixed. The matrix of station $A$ is, with rows for detectors and columns for signal~1, signal~2 and the two spare in-channels,
\begin{equation}
U_A=\frac1{425}\begin{pmatrix}340&0&231&108\\-255&0&308&144\\0&340&-108&231\\0&-255&-144&308\end{pmatrix}.
\end{equation}
$U_B$ is obtained from it by replacing the signal columns $u_1,u_2$ by $(11u_1+60u_2)/61$ and $(-60u_1+11u_2)/61$.

Each station computes an outcome $\pm1$ from its own counts. If the number of signal bosons at the station, known from the total count and the setting, is not one, the outcome is $+1$. For setting $0$ and one signal boson the outcome is $+1$ for detectors 1 and 2 and $-1$ for 3 and 4. For setting $1$ and one signal boson the outcome is $+1$ for the count patterns $111$, $112$, $114$, $122$, $124$, $133$, $134$, $222$, $223$, $244$ and $-1$ for the others. No run is discarded.

With probability $\frac12$ both signals go to the same station; the two outcomes are then $+1$ for all settings and contribute $2$ to the CHSH expression $E_{00}+E_{01}+E_{10}-E_{11}$. Otherwise each station receives one signal boson, in the state $(\ket{1}_A\ket{2}_B+\ket{2}_A\ket{1}_B)/\sqrt2$ of the signal labels. All probabilities are rational; the amplitudes of a station with setting $1$ are $3\times3$ permanents. The result is
\begin{equation}
E_{00}+E_{01}+E_{10}-E_{11}=1+\frac12\cdot\frac{5028116845076690977832864434}{2475432723804569244384765625}\approx2.0156 .
\end{equation}
The matrices and the outcome functions were found by numerical optimisation and then rounded to rational values. We do not claim that the value is maximal.

\section{Ancillary files}\label{app:anc}

The script \texttt{verify\_hidden\_order.py} needs Python~3.8 or later and no other package. It reads the certificates from \texttt{certificates.json} and checks the following items, in exact rational arithmetic except where noted:
\begin{itemize}
\item Lemma~\ref{lem:observed} on a network with three sources and five channels in all $256$ configurations, for bosons and fermions, and Proposition~\ref{prop:signed} on sample networks;
\item the experiments of Theorem~\ref{thm:one}(c) and the rates of order two in Sec.~\ref{sec:weak} for sample values of $n$, and the counterexample to the converse of Lemma~\ref{lem:inspect}(a);
\item Theorem~\ref{thm:flow}(b) on sample experiments with three to five channels, by constructing the description or exhibiting a violated inequality, and the equivalence with \eqref{eq:three} for three channels; relation \eqref{eq:cancel} for $200$ random sets of rates, and the example of Sec.~\ref{sec:contextuality};
\item the conditions \eqref{eq:window} and \eqref{eq:three-sign} on a grid of $V$ and $\cos\vartheta$, Table~\ref{tab:centres}, and the other examples of Secs.~\ref{sec:array} and~\ref{sec:phases}, with the relation to state discrimination;
\item Proposition~\ref{prop:four} on sample data, by constructing the rates;
\item Lemma~\ref{lem:rules}(a), (b) for $\nu=2,3,4$ and (c) for $\nu=2,3$, the quantum values in Theorem~\ref{thm:bosons}, the counts for $13$ and $16$ bosons, the model that attains Theorem~\ref{thm:bosons}(c) for $\nu=3,4,5$, and \eqref{eq:overlap}; the thresholds in $J$, $\eta$ and $\vartheta$ in floating point;
\item Lemma~\ref{lem:clique} by complete search for $\nu\le4$, where the bound $r_\nu$ is attained, and the counting identity in its proof for $\nu\le10$;
\item Table~\ref{tab:small}: for every line a certificate that no rates of order $m$ exist above $V^*$, and a polynomial $g$ that attains $V^*$;
\item the values \eqref{eq:pstar} for $m\le20$, with explicit rates of order $m$ at $p=p^*(m)-1$ for $m\le6$;
\item the model of Proposition~\ref{prop:three} and a description of order one for all contexts of four bosons;
\item both models of Proposition~\ref{prop:phase} and the bound \eqref{eq:v-bound} for $N\le9$ (in floating point), and Appendix~\ref{app:bell}.
\end{itemize}

\end{document}